\PassOptionsToPackage{unicode}{hyperref}
\PassOptionsToPackage{hyphens}{url}
\PassOptionsToPackage{dvipsnames,svgnames,x11names}{xcolor}

\documentclass[12pt]{article}
\usepackage{iftex}
\ifPDFTeX
  \usepackage[T1]{fontenc}
  \usepackage[utf8]{inputenc}
  \usepackage{textcomp}
\else
  \usepackage{unicode-math}
  \defaultfontfeatures{Scale=MatchLowercase}
  \defaultfontfeatures[\rmfamily]{Ligatures=TeX,Scale=1}
\fi

\usepackage{lmodern}
\usepackage{graphicx}
\usepackage{pdflscape}
\usepackage{fancyhdr}
\usepackage{listings}
\usepackage[svgnames]{xcolor}
\usepackage{dsfont}
\usepackage{multicol}
\usepackage{mathtools}
\usepackage{bbm}
\usepackage{amsfonts,amssymb,stmaryrd}
\usepackage{blindtext}
\usepackage{titlesec}
\usepackage{amsmath}
\usepackage{algorithmic}
\usepackage{algorithm}
\usepackage{caption}
\usepackage{amsthm}
\usepackage{paralist}
\usepackage{tabularx}
\usepackage{appendix}
\usepackage{CJK,CJKnumb,CJKulem}
\usepackage{bm}
\usepackage{csvsimple}
\usepackage{booktabs}
\usepackage[hidelinks]{hyperref}
\usepackage{tikz}
\usetikzlibrary{positioning}
\usepackage{bibunits}
\usepackage{longtable,array}
\usepackage{etoolbox}
\usepackage{xparse}
\usepackage{bookmark}

\IfFileExists{upquote.sty}{\usepackage{upquote}}{}
\IfFileExists{microtype.sty}{%
  \usepackage{microtype}
  \UseMicrotypeSet[protrusion]{basicmath}
}{}
\IfFileExists{xurl.sty}{\usepackage{xurl}}{}
\IfFileExists{footnotehyper.sty}{\usepackage{footnotehyper}}{\usepackage{footnote}}

\makeatletter
\@ifundefined{KOMAClassName}{%
  \IfFileExists{parskip.sty}{\usepackage{parskip}}{%
    \setlength{\parindent}{0pt}
    \setlength{\parskip}{6pt plus 2pt minus 1pt}}
}{\KOMAoptions{parskip=half}}
\makeatother

\makeatletter
\ifx\paragraph\undefined\else
  \let\oldparagraph\paragraph
  \renewcommand{\paragraph}{%
    \@ifstar\xxxParagraphStar\xxxParagraphNoStar}
  \newcommand{\xxxParagraphStar}[1]{\oldparagraph*{#1}\mbox{}}
  \newcommand{\xxxParagraphNoStar}[1]{\oldparagraph{#1}\mbox{}}
\fi
\ifx\subparagraph\undefined\else
  \let\oldsubparagraph\subparagraph
  \renewcommand{\subparagraph}{%
    \@ifstar\xxxSubParagraphStar\xxxSubParagraphNoStar}
  \newcommand{\xxxSubParagraphStar}[1]{\oldsubparagraph*{#1}\mbox{}}
  \newcommand{\xxxSubParagraphNoStar}[1]{\oldsubparagraph{#1}\mbox{}}
\fi
\makeatother

\makeatletter
\patchcmd\longtable{\par}{\if@noskipsec\mbox{}\fi\par}{}{}
\makeatother
\makesavenoteenv{longtable}

\makeatletter
\def\maxwidth{\ifdim\Gin@nat@width>\linewidth\linewidth\else\Gin@nat@width\fi}
\def\maxheight{\ifdim\Gin@nat@height>\textheight\textheight\else\Gin@nat@height\fi}
\makeatother
\setkeys{Gin}{width=\maxwidth,height=\maxheight,keepaspectratio}

\newcommand{\mycomment}[1]{}

\newcommand{\appropto}{\mathrel{\vcenter{
  \offinterlineskip\halign{\hfil$##$\cr
    \propto\cr\noalign{\kern2pt}\sim\cr\noalign{\kern-2pt}}}}}

\newcommand{\rd}{\, {\rm d}}

\newcommand{\E}{\mathbb{E}}
\newcommand{\R}{\mathbb{R}}

\makeatletter
\def\fps@figure{htbp}
\makeatother

\makeatletter
\@ifpackageloaded{caption}{}{\usepackage{caption}}
\AtBeginDocument{%
\ifdefined\contentsname
  \renewcommand*\contentsname{Table of contents}
\else
  \newcommand\contentsname{Table of contents}
\fi
\ifdefined\listfigurename
  \renewcommand*\listfigurename{List of Figures}
\else
  \newcommand\listfigurename{List of Figures}
\fi
\ifdefined\listtablename
  \renewcommand*\listtablename{List of Tables}
\else
  \newcommand\listtablename{List of Tables}
\fi
\ifdefined\figurename
  \renewcommand*\figurename{Figure}
\else
  \newcommand\figurename{Figure}
\fi
\ifdefined\tablename
  \renewcommand*\tablename{Table}
\else
  \newcommand\tablename{Table}
\fi
}
\@ifpackageloaded{float}{}{\usepackage{float}}
\floatstyle{ruled}
\@ifundefined{c@chapter}{\newfloat{codelisting}{h}{lop}}{\newfloat{codelisting}{h}{lop}[chapter]}
\floatname{codelisting}{Listing}

\newtheorem{theorem}{Theorem}[section]
\makeatother

\makeatletter
\@ifpackageloaded{caption}{}{\usepackage{caption}}
\@ifpackageloaded{subcaption}{}{\usepackage{subcaption}}
\makeatother

\ifLuaTeX
  \usepackage{selnolig}
\fi
\usepackage[]{natbib}
\defaultbibliographystyle{abbrvnat}
\defaultbibliography{sample}

\hypersetup{
  pdftitle={Title},
  pdfauthor={Author 1; Author 2},
  pdfkeywords={3 to 6 keywords, that do not appear in the title},
  colorlinks=true,
  linkcolor={blue},
  filecolor={Maroon},
  citecolor={Blue},
  urlcolor={Blue},
  pdfcreator={LaTeX via pandoc}}

\newtheorem{assumption}{Assumption}[section]
\newtheorem{proposition}{Proposition}

\newtheorem{lemma}{Lemma}
\newcommand{\anon}{1}

\definecolor{darkred}{RGB}{140,0,0}

\begin{document}

\def\spacingset#1{\renewcommand{\baselinestretch}%
{#1}\small\normalsize} \spacingset{1}


\if1\anon
{
\title{Exponentially Tilted SBI and Splitting Methods for Conditionally Affine Square-Root Diffusions}
  \author{Petar Jovanovski$^1$, 
     Andrew Golightly$^3$, 
    Umberto Picchini$^2$,\\  
    Massimiliano Tamborrino$^4$ 
    }
    \date{\small $^1$ Centre for Mathematical Sciences, Lund University, Sweden.\\
$^2$ Department of Mathematical Sciences, Chalmers University of Technology and the University of
Gothenburg, Sweden.\\
         $^3$ Department of Mathematical Sciences, Durham University, UK.\\
         $^4$ Department of Statistics, University of Warwick, UK.}
  \maketitle
} \fi

\if0\anon
{
  \bigskip
  \bigskip
  \bigskip
  \begin{center}
    {\LARGE Exponentially Tilted SBI and Splitting Methods for Conditionally Affine Square-Root Diffusions}
\end{center}
  \medskip
} \fi

\bigskip

\begin{abstract}
Simulation-based inference for multivariate nonlinear stochastic differential equations faces two computational difficulties: many simulator calls are spent at parameters producing simulated data whose summaries fall far from the summary of the observed data, while numerical discretization can distort the simulated dynamics across the parameter regions explored during inference. We address both within approximate Bayesian computation (ABC) with sequential Monte Carlo (ABC--SMC). First, we introduce an exponential tilt of the summary law toward the observed summary that concentrates simulator calls on parameters compatible with the observation. We show that the normalizing constant of the tilt is an average of ABC likelihoods over a Rayleigh distribution of tolerances, and use it to guide parameter proposals without changing the ABC target. The strength of the tilt is calibrated automatically from prior-predictive simulations. Second, we identify a class of conditionally affine square-root diffusions and develop splitting methods for this class. Across biochemical reaction networks and a stochastic Hodgkin–Huxley model, the splitting methods yield more robust simulations and posterior approximations that remain accurate at substantially coarser time steps than Euler–Maruyama. Separately, tilted ABC–SMC reaches comparable posterior accuracy to standard ABC–SMC, with approximately three to eight times fewer simulator calls.
\end{abstract}

\noindent%
{\it Keywords:} splitting methods, chemical Langevin equation, approximate Bayesian computation, neural summary statistics, partial observations, multivariate nonlinear stochastic differential equations.

\spacingset{1.8} 
\begin{bibunit}  

\section{Introduction}
\label{sec:intro}
We study Bayesian parameter inference for multivariate nonlinear stochastic differential equations (SDEs), with particular emphasis on diffusion approximations of Markov jump processes. These models include the chemical Langevin equation (CLE) \citep[e.g.][]{gillespie2000chemical,higham2008modeling}, and
neuronal models with diffusion-approximated gating dynamics such as stochastic 
Hodgkin--Huxley \citep{fox1994emergent,ermentrout2010mathematical}. These
models are central to systems biology, neuroscience, and epidemiology, yet
inference remains challenging. The SDEs are driven by square-root and often non-commutative noise and generally lack closed-form transition densities. Likelihood evaluation is therefore analytically intractable, and simulation requires numerical discretization. Available data are also often
incomplete: only some components of the system are observed, measurements are
collected at discrete time points with potentially large sampling intervals,
and observations may be corrupted by noise.

Approximate Bayesian computation (ABC) bypasses likelihood evaluation by
simulating from the model and retaining simulations whose summaries lie within a prescribed tolerance of the observed summary
\citep{beaumont2002approximate,marin2012approximate,sisson2018handbook}. Here, the simulator comprises numerical integration of the latent SDE followed by simulation from the observation model (e.g. choosing observable components and adding noise). ABC with sequential Monte Carlo (ABC--SMC) progressively reduces this tolerance across multiple rounds and moves a weighted particle population
toward the ABC posterior \citep{beaumont2009adaptive,toni2009approximate}. For SDEs, this
approach encounters two interacting difficulties. First, many simulator calls are spent at parameters whose summaries fall far from the observed summary, particularly during early rounds when the algorithm explores broad regions of the prior. Learned summaries can improve the informativeness and dimension of
the comparison, but they do not
remove the mismatch between simulated and observed data due to stochasticity. Posterior
contraction can therefore require a large number of simulator calls. Guided parameter proposals can improve efficiency by focusing on parameter
regions compatible with the observed summaries
\citep{picchini2025guided}. Second,
the numerical solver is part of the simulator and hence part of the
inferential model. Discretization errors in the solver affect both the simulations used to
learn the summary map and those used during inference, and can therefore alter the resulting posterior \citep{buckwar2020spectral}.

Our first contribution addresses the \lq\lq efficiency\rq\rq of the sampling procedure. Data-conditional simulation \citep{jovanovski2023towards} guides trajectories
towards the observations but generally requires model-specific tuning and
an approximate importance-sampling correction. We leave the simulator unchanged
and instead use an exponential tilt of the summary law towards the observed
summary to concentrate simulator calls on parameters compatible with the
observation. The tilted law admits a Kullback--Leibler regularized
variational characterization through the Gibbs variational principle
\citep{polyanskiy2025information}. We show in
Proposition~\ref{prop:normalizer-abc} that its normalizing constant is an average of ABC likelihoods over a Rayleigh distribution of tolerances. Since we are using an identity kernel when comparing the summaries, each ABC likelihood is the probability that a simulated summary lies within a given tolerance of the observed summary. Therefore, the normalizing constant measures compatibility with the observation across tolerances. We use this normalizing constant to construct a parameter proposal that favors parameters with high average compatibility. A scale parameter controls the strength of the tilt and is calibrated
automatically from prior-predictive simulations (PPS) using an effective sample size criterion. The tilt changes which parameters are simulated and how fast the tolerance decreases, but it does not change the ABC target. Remarkably, the proposed tilted approach does not depend on the considered class of SDEs, so its impact goes beyond it.

The standard numerical approach for simulating multivariate SDEs with non-commutative noise is the Euler--Maruyama (EuM) method, which is simple but has well-documented shortcomings \citep{buckwar2022splitting,stuart,tubikanec2022qualitative}. In particular, it can
distort oscillatory dynamics, violate non-negativity of the state-space, and require very small
time steps to remain stable across the parameter region explored during inference. These deficiencies are especially detrimental in simulation-based inference, where every simulation must produce a
valid and sufficiently accurate trajectory for the inferred posterior to be
meaningful. Higher-order methods such as Milstein can improve accuracy but still fail to preserve relevant properties of the model and are
considerably more expensive for systems with non-commutative noise \citep{pieschner2020bayesian,kastner2023analysis}, being therefore 
impractical at the simulation scale required by ABC.

Our second contribution addresses the numerical  problem by identifying a
class of conditionally affine square-root (CASR) diffusions that includes many models, such as biochemical reaction networks and diffusion-approximated stochastic neuronal models. Here, we develop two numerical splitting methods for this class, based on 
a three-step procedure: first, decompose the initial SDE into solvable subequations; second, solve each subequation; third, compose the subequation solutions to obtain an approximation of the initial SDE solution. These schemes have been recently shown to preserve important model properties such as oscillatory dynamics \citep{buckwar2022splitting}, boundary and state space \citep{tubikanec2022qualitative, fang2026splitting}, among other properties. The first splitting scheme we develop here updates each coordinate while holding the others fixed, using a Lamperti transform and a subsequent splitting into exactly solvable subproblems. The scheme incorporates reflection or absorption at the boundary to enforce non-negativity and, in our numerical experiments, maintains oscillatory dynamics and achieves greater accuracy than EuM at coarser time steps. However, coordinate-wise splitting can introduce an artificial drift. In Theorem~\ref{thm:spurious-drift}, we characterize this additional term and establish conditions under which it vanishes. For models in which this term is non-negligible, we propose an alternative splitting that updates the stochastic part jointly and composes exact coordinate-wise ODE flows for the conditionally affine drift. An earlier version of this work appeared as a preprint
\citep{jovanovski2025simulation}. The present manuscript supersedes
that version, with substantially revised numerical methods and the completely new exponential tilting framework for ABC--SMC.

The two methodological contributions address different parts of the inferential procedure. Tilting improves how simulator calls are allocated
during ABC--SMC, whereas the splitting methods control the cost and numerical accuracy of each call. We examine the impact of tilting and splitting on inference in the simulation studies. Across
Lotka--Volterra, Repressilator, NF-$\kappa$B, and stochastic
Hodgkin--Huxley models, the splitting methods result in posterior approximations that are accurate at substantially coarser time steps than EuM. In the tilting
experiments, where both tilted ABC-SMC and forward ABC-SMC use the same splitting scheme, tilted ABC--SMC contracts toward the reference posterior using approximately three to eight times fewer simulator calls than forward ABC--SMC, while retaining the same inferential target. Finally, combining splitting and tilting on the NF-$\kappa$B model, the posterior
means stabilize approximately 7 times faster in computation time than with EuM and forward ABC--SMC.

The remainder of this paper is organised as follows. Section~\ref{sec:inf-problem} formulates the inferential problem and reviews
ABC--SMC with learned summaries. Section~\ref{sec:CASR} introduces
the CASR class and develops the splitting methods. Section~\ref{sec:tilted-sbi} develops the exponential tilt, the guided parameter proposal and tolerance update, and the automatic calibration. Section~\ref{sec:simulation-studies} reports the simulation studies. Additional methodological and simulation results can be found in the Supplementary Material section, and proofs in Appendix~\ref{app:proofs}. Code to reproduce our results is available at \url{https://github.com/petarjovanovski/tiltedsbi}.

\section{Inference problem}
\label{sec:inf-problem}
We formulate the inference problem using chemical reaction networks (CRNs) as a motivating class of models. The tilting construction applies more generally, while the splitting methods exploit the CASR structure arising in their diffusion approximations under the conditions specified in Section~\ref{sec:CASR}. We consider a CRN with $d$ species $\mathcal{S}_1,\ldots,\mathcal{S}_d$ 
interacting through $n_r$ reactions
\[
  \mathcal{R}_j: \nu_{1,j}^- \mathcal{S}_1 + \cdots + \nu_{d,j}^- \mathcal{S}_d 
  \xrightarrow{k_j}
  \nu_{1,j}^+ \mathcal{S}_1 + \cdots + \nu_{d,j}^+ \mathcal{S}_d, 
  \qquad j=1,\ldots,n_r,
\]
where $\nu^-_{i,j}$ and $\nu^+_{i,j}$ denote the numbers of molecules of species $\mathcal S_i$ consumed and produced, respectively, by reaction $\mathcal R_j$, and $k_j$ is its kinetic rate constant. The net stoichiometric vectors are $\nu_j=\nu_j^+-\nu_j^-$, and
$\nu=[\nu_1,\ldots,\nu_{n_r}]\in\mathbb Z^{d\times n_r}$
is the stoichiometric matrix. Let $x_t=(x_{t,1},\ldots,x_{t,d})^\top \in \mathbb{R}^d_+$ denote a continuous-state (diffusion) approximation to the vector of molecule counts at time $t$, and let $a(x_t)=(a_1(x_t),\ldots,a_{n_r}(x_t))^\top\in\mathbb{R}_+^{n_r}$ denote the propensity vector at state $x_t$. Under the diffusion approximation, the reaction dynamics are
described by the CLE \citep{gillespie2000chemical}
\begin{equation}\label{eq:cle-vector}
  \rd X_t = \nu\, a(X_t)\rd t
  + \nu\,\mathrm{diag} \left(\sqrt{a(X_t)}\right)\rd W_t,
  \quad X_0=x_0\in\mathbb{R}_+^d,
\end{equation}
where $W_t\in\mathbb{R}^{n_r}$ is an $n_r$-dimensional standard Brownian motion.

For this illustratory model, the goal is to infer the posterior distribution of $\theta = (k_1, \ldots, k_{n_r}, \lambda)$,
where $k_j$ are kinetic rate constants and $\lambda$ collects any remaining parameters 
(e.g., Hill constants), given noisy partial observations of the process. In particular, suppose $d_{\rm o} 
\leq d$ components are observed at $n$ time points $t_\ell$, with sampling rate $\Delta = t_{\ell+ 1} - t_\ell$, $\ell=1,\ldots,n$. Without loss of generality, assume the state is ordered so that 
the first $d_{\rm o}$ components are observed, and write $X^\mathrm{o}_{t_\ell} = 
(X_{t_\ell,1},\ldots,X_{t_\ell,d_{\rm o}})$ for the observed subvector, subsequently denoted $x^\mathrm{o}_{\ell}$ for ease of reading. The observation 
model is $Y^{\rm o}_\ell = X^{\rm o}_{t_\ell} + \xi_\ell$, $\xi_\ell \sim \mathcal{N}_{d_{\rm o}}(0, \Sigma^{\rm o})$, where $\mathcal{N}_{d_{\rm o}}(m,\Sigma)$ denotes the $d_{\rm o}$-dimensional Gaussian distribution with mean $m$ and covariance matrix $\Sigma$. For given observations $y^{\rm o} = (y^{\rm o}_1, \ldots, y^{\rm o}_n)$ and a prior $\pi(\theta)$, the posterior is $\pi(\theta \mid y^{\rm o}) \propto \pi(\theta)\, 
p^Y_\theta(y^{\rm o})$, where the likelihood function 
\begin{equation}\label{eq:likelihood}
  p^Y_\theta(y^{\rm o}) = \int \prod_{\ell=1}^n 
  \phi_{d_{\rm o}}(y^{\rm o}_\ell \mid x^{\rm o}_\ell, \Sigma^{\rm o})\, 
  p^X_\theta(x_\ell \mid x_{\ell-1}) \rd x_{1:n}
\end{equation}
involves a $dn$-dimensional integral over the latent space and the unknown transition densities $p^X_\theta(x_\ell \mid x_{\ell-1})$ of the 
SDE, and $\phi_{d_{\rm o}}(\cdot \mid m, \Sigma)$ denotes the density of a $d_{\rm o}$-dimensional Gaussian distribution with mean $m$ and covariance matrix $\Sigma$. Therefore, \eqref{eq:likelihood} is analytically intractable. 

\subsection{ABC}\label{sec:abc-smc}
Simulation-based inference (SBI, see \cite{cranmer2020frontier} for a review) bypasses likelihood evaluation by repeated simulations from the model at many different parameter configurations. A widely studied SBI approach is approximate Bayesian computation (ABC). ABC simulates from the model and retains simulations whose summaries lie within a prescribed tolerance
of the observed summary \citep{beaumont2002approximate, marin2012approximate}. In this section, we outline some basic notions of ABC, regardless of the specific SDE used in the inference problem.
For a proposed parameter draw $\theta$, assume the ability to simulate a sample $y \sim p^Y_\theta$ from the observation model, which is then compressed
into a summary vector $s = S(y)$. For a scaling matrix $V$, we denote the Mahalanobis discrepancy between $s$ and the observed summary $s^{\rm o} = S(y^{\rm o})$ by $D(s, s^{\mathrm{o}}) = \sqrt{(s - s^{\mathrm{o}})^\top V^{-1}(s - s^{\mathrm{o}})}$, and the ABC likelihood at tolerance $\varepsilon > 0$ by 
\begin{equation}
   L_\varepsilon(\theta)
  = \int \mathds{1}\left(D(S(y), s^{\mathrm{o}}) \leq \varepsilon\right) p^Y_\theta(y) \, {\rm d}y,
  \label{eq:abc-likelihood}
\end{equation}
for an identity function $\mathds{1}(\cdot)$ taking value 1 when the discrepancy is smaller than $\varepsilon$ and 0 otherwise.
The ABC posterior is then $\pi_\varepsilon(\theta \mid s^{\mathrm{o}})
  \propto \pi(\theta)\, L_\varepsilon(\theta)$ which converges to the true posterior as $\varepsilon \to 0$ when $S$ is sufficient for $\theta$ \citep{sisson2018handbook}. For brevity, we write $s \sim p^S_\theta$ to mean $s = S(y)$ with $y \sim p^Y_\theta$, and henceforth drop the explicit dependence on $y$. Among the existing variants of ABC algorithms, we use ABC--SMC
\citep{beaumont2009adaptive, toni2009approximate}, which runs $R$ rounds with
decreasing tolerances $\varepsilon_1 > \cdots > \varepsilon_R$. At round $r=1$, parameters (named ``particles'' in the SMC context) are sampled independently from the prior until $M$ particles $\theta_1^{(1:M)}$ with positive estimated ABC likelihood have been retained. At round $r > 1$, an ancestor $\theta^*$ is drawn with repetition from the cloud of particles $\theta_{r-1}^{(1:M)}$ with associated normalized particle weights $\omega^{(1:M)}_{r-1}$ obtained in the previous round, and then perturbed as $\theta_r^{(m)} \sim \mathcal{N}(\theta^*, \Sigma_{r-1})$,
where $\Sigma_{r-1}$ is twice the weighted sample covariance of the particles population at round $r-1$ 
\citep{beaumont2009adaptive, filippi2013optimality}. Therefore, the proposal distribution at round $r$ is
\begin{equation}
  q_r(\theta)
  = \sum_{m=1}^{M} \omega_{r-1}^{(m)}\,
    \phi_p\left(\theta \mid \theta_{r-1}^{(m)}, \Sigma_{r-1}\right).
    \label{eq:smc-proposal}
\end{equation}
The ABC likelihood~\eqref{eq:abc-likelihood} at a specific value of $\theta$ can be estimated via Monte Carlo from a set of $P$ samples $s_{1:P} \overset{\mathrm{iid}}{\sim} p^S_\theta$, resulting in 
\begin{equation}
  \widehat{L}_{\varepsilon_r}(\theta)
  = \frac{1}{P} \sum_{j=1}^{P}
    \mathds{1}\left(D(s_j, s^{\mathrm{o}}) \leq \varepsilon_r\right). \label{eq:estimate-abc-likelihood}
\end{equation}
In this general case, where $P\geq 1$, the importance weight for particle $\theta_r^{(m)}$ is then given by $\omega_r^{(m)} \propto \widehat{L}_{\varepsilon_r}(\theta_r^{(m)}) \, \pi(\theta_r^{(m)}) / q_r(\theta_r^{(m)})$, see e.g. \cite{sisson2018handbook}, and for the typically used value of $P=1$, the weight reduces to $\omega_r^{(m)} \propto \pi(\theta_r^{(m)}) / q_r(\theta_r^{(m)})$. The tolerance $\varepsilon_r$ is set adaptively as the $\alpha$-th percentile of the distances corresponding to accepted samples obtained in the previous round. The summary map \(S(\cdot)\) is learned from PPS. In our implementation, to learn the summary statistics we use a partially exchangeable network (PEN; see also \citealp{wiqvist2019partially}) with convolutional input layers \mbox{for multivariate time series.} 

Two distinct issues govern the performance of the resulting ABC procedure. First, many simulator calls are spent at parameters whose summaries fall far from $s^{\rm o}$, leading to many rejected particles and thus high computational cost. Section~\ref{sec:tilted-sbi} uses an exponential tilt of the summary law to concentrate simulator calls on parameters compatible with $s^{\rm o}$: the normalizing constant of the tilt, estimated from each sample $s_{1:P}$, guides the parameter proposal. The ABC likelihood estimator is unchanged and the importance weights account for the guided proposal exactly, so tilting accelerates posterior contraction without changing the inferential target. Second, numerical errors
alter the simulator-induced summary distribution and thereby the ABC posterior.
Because $S(\cdot)$ is learned from simulated paths and
$\widehat L_\varepsilon$ is evaluated using the resulting summaries, these
errors propagate directly into inference. Section~\ref{sec:splitting-method}
addresses this problem by developing more accurate and stable numerical
integrators.

\section{Conditionally affine square-root SDEs}
\label{sec:CASR}
Many models arising as diffusion approximations of Markov jump processes exhibit a related
structure: when viewed componentwise with other coordinates fixed, a subset
(sometimes all) of the coordinates resemble a square-root diffusion with affine drift. More precisely, for a $d$-dimensional SDE for
$X_t = (X_{t,1}, \ldots, X_{t,d})^\top$, we say that this is a conditionally affine square-root (CASR) SDE if there exists a subset $\mathcal C \subseteq \{1,\ldots,d\}$ such that,
for each $i \in \mathcal C$, the equation for $X_{t,i}$ can be written as
\begin{equation}
\rd X_{t,i}
= (\alpha_i(X_{t,-i}) + \beta_i(X_{t,-i}) X_{t,i})\rd t
+ \sqrt{\gamma_i(X_{t,-i}) + \delta_i(X_{t,-i}) X_{t,i}}\rd B_{t,i}, \label{eq:CASR}
\end{equation}
where $X_{t,-i}$ denotes all components except $X_{t,i}$, the coefficient functions
$\alpha_i,\beta_i,\gamma_i,\delta_i$ depend only on $X_{t,-i}$, and $B_{t,i}$ are
correlated standard Brownian motions. When $X_{t,-i}$ is fixed at a value $x_{-i}$,
the coefficient functions become constants and \eqref{eq:CASR} reduces to
\begin{equation}
\rd X_{t,i}
= (\tilde \alpha_i + \tilde \beta_i X_{t,i})\rd t
+ \sqrt{\tilde \gamma_i + \tilde \delta_i X_{t,i}}\rd B_{t,i}, \label{eq:cir-type}
\end{equation}
with $\tilde\gamma_i+ \tilde\delta_i x>0$, 
which is closely related to the Cox--Ingersoll--Ross (CIR) process. Motivated by the approach of
\citet{kelly2023adaptive}, we develop a Lamperti-based splitting
method in Section~\ref{sec:splitting-method}. We establish a mild structural condition under which the scalar form~\eqref{eq:cir-type} arises. This same condition gives rise to a conditionally linear drift subproblem, which motivates a second splitting method. To show that the CLE takes the CASR form, we partition the reactions for species $\mathcal{S}_i$ into $J_i=\{j:a_j(x_t)\text{ depends on }x_{t, i}\}$ and 
$J_i^c=\{1,\ldots,n_r\}\setminus J_i$.
We impose the following condition.
\begin{assumption}[Conditional linearity]\label{ass:cond-linear}
For each species $\mathcal S_i$, fix the remaining coordinates at
$X_{t, -i} = x_{t, -i}$. For every reaction $j$ with $\nu_{ij}\neq0$, the propensity
functions satisfy $a_j(x)=\kappa_j(x_{t,-i}), \, j\in J_i^c$, $a_j(x)=\kappa_j(x_{t, -i})x_{t, i}, \, j\in J_i$, where $\kappa_j:\mathbb R_+^{d-1}\to\mathbb R_+$ are nonnegative
coefficient functions depending only on $x_{t, -i}$.
\end{assumption}

\begin{proposition}\label{prop:cle-conditional-structure}
Suppose Assumption~\ref{ass:cond-linear} holds and write
$\tilde\kappa_j=\kappa_j(x_{-i})$. Then (i) fixing the remaining
coordinates yields the scalar CASR equation~\eqref{eq:cir-type}, with
$\tilde\alpha_i=\sum_{j\in J_i^c}\nu_{ij}\tilde\kappa_j$,
$\tilde\beta_i=\sum_{j\in J_i}\nu_{ij}\tilde\kappa_j$,
$\tilde\gamma_i=\sum_{j\in J_i^c}\nu_{ij}^2\tilde\kappa_j$ and
$\tilde\delta_i=\sum_{j\in J_i}\nu_{ij}^2\tilde\kappa_j$;
(ii) the drift subproblem $\rd x=\nu a(x)\rd t$ is conditionally
affine, with the conditional affine ODEs $\rd x_i=(\tilde\alpha_i+\tilde\beta_i x_i)\rd t$.
\end{proposition}
The conditional drift equation in part~(ii) has the exact solution
\begin{equation}
\rd X_{t,i}=(\tilde\alpha_i+\tilde\beta_iX_{t,i})\rd t,
\qquad
\Phi_{i,h}(x)
=
x e^{\tilde\beta_i h}
+
\frac{\tilde\alpha_i}{\tilde\beta_i}
\left(e^{\tilde\beta_i h}-1\right),
\label{eq:cond-linear-drift}
\end{equation}
where $\Phi_{i,h}(x)$ denotes the ODE solution after time $h$
starting from $X_{t,i}=x$. Assumption~\ref{ass:cond-linear} supports two splitting methods. The first applies a Lamperti-based splitting to each scalar SDE~\eqref{eq:cir-type}, with the remaining coordinates held fixed. The second separates the full SDE into drift and diffusion
subproblems, approximating the drift flow by composing the exact coordinate-wise ODE solutions~\eqref{eq:cond-linear-drift}.

Well known CRNs belonging to this class include Lotka--Volterra,
Repressilator, NF-$\kappa$B, Michaelis--Menten, Two-pool, SEIR, $\beta$-insulin-glucose models, as shown in Appendix~\ref{app:all-models}. The approach is not limited to CRNs, but is also applicable to other diffusion-approximated models and SDEs, as illustrated using the stochastic Hodgkin--Huxley model in Section~\ref{sec:simulation-studies}.

\subsection{Simulation}
\label{sec:splitting-method}
We discretize $[0,T]$ with observation times $t_0=0<t_1<\cdots<t_n=T$ and divide each
observation interval into $A\ge 1$ substeps of size $h=\Delta/A,\, \ell=1,\ldots, n$. This yields a refined grid $\tau_k = kh$ for $k = 0, \ldots, nA$, where $\tau_{\ell A} = t_\ell$. We denote by $\widehat X_{k,i}$ the numerical approximation of $X_{\tau_k,i}$, and by $\widehat X_k$ the full state approximation of $X_{\tau_k}$.
The most commonly used numerical method for the CLE~\eqref{eq:cle-vector} is the EuM method
\begin{equation}\label{eq:em-step}
\widehat X_{k+1}
= \widehat X_k
+ \nu\, a \left(\widehat X_k\right)h
+ \nu\,\mathrm{diag} \left(\sqrt{a \left(\widehat X_k\right)}\right)\Delta W_k,
\end{equation}
where $\Delta W_k = (\Delta W_{k,1}, \ldots, \Delta W_{k,n_r})^\top \sim \mathcal{N}(0, hI_{n_r})$. EuM is cheap per step but fails to preserve structural properties such as non-negativity. In this section, we derive two splitting methods that exploit the structure identified in Section~\ref{sec:CASR}. The first is a
coordinate-wise Lamperti splitting for CASR SDEs. The second is a
drift-diffusion splitting for CRNs satisfying Assumption~\ref{ass:cond-linear}, which avoids coordinate-wise splitting of the stochastic part.

\subsubsection{Lamperti splitting for CASR coordinates}
\label{sec:within-component}
Fix the remaining coordinates and consider the SDE for $X_{t,i}$ alone. As shown
in Section~\ref{sec:CASR}, this yields the scalar form~\eqref{eq:cir-type}.
Applying the Lamperti transform
$U_{t,i} = 2\sqrt{\tilde\gamma_i + \tilde\delta_i X_{t,i}}\,/\,|\tilde\delta_i|$
gives
$\rd U_{t,i} = (c_i / U_{t,i} + b_i U_{t,i})\rd t + \mathrm{sign}(\tilde\delta_i)\rd B_{t,i}$,
where
$c_i = 2\tilde\alpha_i/\tilde\delta_i - 2\tilde\beta_i\tilde\gamma_i/\tilde\delta_i^2 - 1/2$
and $b_i = \tilde\beta_i/2$. The transformed SDE admits a natural splitting into a
deterministic and a stochastic subproblem, both of which can be solved exactly.
We denote their solutions over a time step $h$, starting from $z$, by
$\Phi_{h, i}^{\mathrm{ODE}}$ and $\Phi_{h, i}^{\mathrm{SDE}}$:
\begin{align}
\rd U_{t,i}^{[1]} &= \left(\frac{c_i}{U_{t,i}^{[1]}} + b_i U_{t,i}^{[1]}\right)\rd t,
& \Phi_{h, i}^{\mathrm{ODE}}(u) &= \sqrt{\left(u^2 + \frac{c_i}{b_i}\right)e^{2b_ih} - \frac{c_i}{b_i}},
\label{eq:ode-subproblem} \\
\rd U_{t,i}^{[2]} &= \mathrm{sign}(\tilde\delta_i) \rd B_{t,i},
& \Phi_{h, i}^{\mathrm{SDE}}(z) &= z + \mathrm{sign}(\tilde\delta_i)\,\Delta B_{k,i}.
\label{eq:sde-subproblem}
\end{align}
We compose the subflows of the Lamperti-transformed SDE in $U_{t,i}$ using either Lie--Trotter or Strang splitting:
$\Phi_{h,i}^{\mathrm{LT}}=\Phi_{h, i}^{\mathrm{SDE}}\circ\Phi_{h, i}^{\mathrm{ODE}}$,
$\Phi_{h,i}^{\mathrm{Strang}}=\Phi_{h/2,i}^{\mathrm{ODE}}\circ\Phi_{h, i}^{\mathrm{SDE}}\circ\Phi_{h/2,i}^{\mathrm{ODE}}$.
The solution is mapped back to the original variable via
$\widehat X_{k+1,i} = \tilde\delta_i (U_{k+1,i})^2/4 - \tilde\gamma_i/\tilde\delta_i$. For a multivariate system, let $\Psi_{h, i}$ denote the map that updates only coordinate $i$
while freezing the remaining coordinates. A full update of all components is obtained by composing the $\Psi_{h, i}$ across
coordinates, using either Lie--Trotter or Strang composition. The explicit aggregated increment, boundary handling and implementation details are given in Appendix~\ref{app:casr-derivation}. A limitation of coordinate-wise splitting is that coordinates are updated
sequentially, so the noise of a coordinate is evaluated at a state that already
contains the noise of the coordinates updated before it. This induces an $O(h)$
bias in the drift whenever the diffusion of one coordinate depends on another, as shown in the Theorem below.
\begin{theorem}\label{thm:spurious-drift}
Consider the Lamperti splitting of the CLE~\eqref{eq:cle-vector} with the coordinates
updated by Lie--Trotter composition in the order given by a permutation $\mathcal O$
of $\{1,\ldots,d\}$, and write $\ell\prec_{\mathcal O} i$ if coordinate $\ell$ is
updated before coordinate $i$. Then, the one-step increment $\Delta X=\widehat X_{k+1}-\widehat X_k$ at each coordinate $i$
satisfies
\begin{equation}\label{eq:spurious-mean}
\mathbb E(\Delta X_i\mid\widehat X_k=x)=h\,\mu_i(x)+h\,b^{\mathcal O}_i(x)+O(h^2),
\qquad
b^{\mathcal O}_i(x)=\frac12\sum_{\ell\prec_{\mathcal O} i}\partial_{x_\ell}\Sigma_{i\ell}(x).
\end{equation}
Moreover,
$b^{\mathcal O}\equiv0$ for every ordering $\mathcal O$ if and only if
$\partial_{x_\ell}\Sigma_{i\ell}\equiv0$ for all $i\neq\ell$.
\end{theorem}
For the Repressilator and Hodgkin--Huxley model considered in Section~\ref{sec:simulation-studies}, the noise coupling is absent, so $b^{\mathcal O}=0$. For the Lotka--Volterra model, the coupling is weak and the Lamperti splitting with Strang composition remains accurate
  (Section~\ref{sec:stability}). For the NF-$\kappa$B
model, the coupling is strong, the spurious drift is non-negligible, and the
Lamperti splitting degrades, which motivates the alternative below.

\subsubsection{Drift-diffusion splitting with conditionally linear ODEs}
\label{sec:ndn}
For CLEs satisfying Assumption~\ref{ass:cond-linear}, we split~\eqref{eq:cle-vector} into its diffusion ${\rm d} X_t=\nu\,\mathrm{diag} \left(\sqrt{a(X_t)}\right)\rd W_t$ and drift ${\rm d} X_t=\nu\,a(X_t) \,{\rm d}t$ parts. Over one step of size $h$, we apply a Strang composition: $\widehat X_{k+1} = \mathcal W_{h/2}\circ\mathcal D_h\circ\mathcal W_{h/2}(\widehat X_k)$, which we call the noise--drift--noise (NDN) Strang splitting scheme, where $\mathcal W$ denotes the solution of the SDE subequation in half a step, and $\mathcal D$ the solution of the drift ODE in a full step. We approximate the solution of the diffusion using EuM~\eqref{eq:em-step}. For the drift step, we solve $\dot X_t=\nu a(X_t)$ by componentwise splitting: under Assumption~\ref{ass:cond-linear}, freezing
$X_{t,-i}$ reduces the $i$th coordinate to the linear ODE
\eqref{eq:cond-linear-drift}. Let $\Phi_{h, i}$ denote this exact one-coordinate drift update. We compose these drift flows symmetrically using Strang splitting $\mathcal D_h
=
\Phi_{h/2, 1}\circ \Phi_{h/2, 2}\circ\cdots\circ \Phi_{h, d}\circ\cdots\circ
\Phi_{h/2, 2}\circ \Phi_{h/2, 1}$. This yields half steps of the diffusion subequation, and half steps of the drift subequation. The key distinction from the Lamperti solver is that the stochastic part is not updated
coordinate by coordinate. The spurious drift $b^{\mathcal O}$ of Theorem~\ref{thm:spurious-drift} therefore does not arise from the diffusion step.

\section{Exponential tilting}
\label{sec:tilted-sbi}
In this section, we use an exponential tilt of the summary law to concentrate the simulator calls of ABC--SMC on parameters compatible with the observation, through a guided parameter proposal and a tolerance update, with an automatic calibration of the tilting strength.

Exponential tilting is a change of measure technique in
which a baseline density is transformed into a tilted density by
reweighting with a positive tilting function followed by normalization \citep{barndorff1989asymptotic}.
In our setting, the baseline law is the simulator-induced summary law
$p^S_\theta$. Although $p^S_\theta$ is not available in analytic form,
the same change of measure construction applies directly on summary
space. We show that the tilt's normalizing constant $Z_{\theta,\tau}$
is an average of ABC likelihoods (Proposition~\ref{prop:normalizer-abc}) and that, together with the Rényi-2 divergence between the tilted and the simulator-induced summary law, it bounds the ABC acceptance probability from above and below (Theorem~\ref{thm:free-energy-abc}). These results motivate the parameter proposal (Section~\ref{sec:lookahead-proposal}) and the calibration of the strength of the tilt $\tau > 0$ (Section~\ref{sec:tau-calibration}).

Let $G_\tau(s, s^{\rm o}) = \exp\left(-D(s,s^{\mathrm{o}})^2 / (2\tau^2)\right)$ denote the tilting function and define 
\begin{equation}
q_{\theta,\tau}(s)
=
\frac{G_\tau(s, s^{\rm o})}{Z_{\theta,\tau}}\, p^S_\theta(s),
\qquad
Z_{\theta,\tau}
= \int G_\tau(s, s^{\rm o}) \, p^S_\theta(s) \rd s. \label{eq:etd}
\end{equation}
The scale $\tau$ is distinct from the ABC tolerance $\varepsilon$: decreasing $\tau$ places greater relative mass on summaries close to $s^{\rm o}$, whereas $q_{\theta, \tau}$ approaches $p^S_\theta$ as $\tau$ increases. The original ABC likelihood $L_\epsilon$ can be expressed under the tilted summary law by including the corresponding importance-sampling ratio. Specifically, for every $\varepsilon > 0$, we have 
\begin{equation}
\label{eq:guided-identity}
L_\varepsilon(\theta)
=
Z_{\theta, \tau}
\int
\frac{
\mathds{1}(D(s,s^{\rm o})\leq\varepsilon)
}{
G_\tau(s,s^{\rm o})
}
\, q_{\theta,\tau}(s) \rd s.
\end{equation}
The tilted law also admits a variational characterization through the
Gibbs variational principle
\citep[Proposition~4.7]{polyanskiy2025information}.
It uniquely balances expected discrepancy from $s^{\rm o}$ against
KL divergence from the simulator-induced law. Specifically,
\[
F_\theta(\tau) = -\log Z_{\theta,\tau}
=
\inf_q
\left(
\mathbb{E}_q\left(\frac{D(S,s^{\rm o})^2}{2\tau^2}\right)
+
\mathrm{KL}(q\|p^S_\theta)
\right),
\]
where the infimum is taken over all probability densities $q$ with
$\mathrm{KL}(q\|p^S_\theta)<\infty$. We refer to $F_\theta(\tau)$ as the free energy. The variational characterization interprets $F_\theta(\tau)$ as the minimum KL-regularized discrepancy cost at scale $\tau$. The normalizing constant itself also has a direct interpretation in terms of ABC likelihoods.
\begin{proposition}
\label{prop:normalizer-abc}
For fixed \(\theta\) and \(\tau>0\), the normalizing constant \(Z_{\theta,\tau}\) is an average of ABC likelihoods over a Rayleigh distribution of tolerances with scale \(\tau\), i.e.
\begin{equation}
\label{eq:normalizer-abc-average}
Z_{\theta,\tau}
=
\int_0^\infty
L_\varepsilon(\theta)\,
\frac{\varepsilon}{\tau^2}
\exp\left(-\frac{\varepsilon^2}{2\tau^2}\right)\rd\varepsilon.
\end{equation}
\end{proposition}
This connects the normalizing constant directly to ABC compatibility across tolerances whose
scale is set by $\tau$. The scale $\tau$ determines which tolerances receive most weight in this average; smaller values of $\tau$ concentrate the averaging on stricter ABC tolerances. Thus, \(\tau\) controls both the concentration of the tilted summary law and the tolerances emphasized by the normalizing constant. Section~\ref{sec:tau-calibration} develops an automatic calibration procedure based on the Rényi-2 divergence \citep{van2014renyi} between the empirical tilted and forward summary distributions.

\subsection{Empirical tilt}
We approximate the tilted summary law using a finite forward sample. Given $P$ forward samples
$s_{1:P}\overset{\mathrm{iid}}{\sim}p^S_\theta$, all generated conditional
on the same $\theta$, define the weights $G_j=G_\tau(s_j, s^{\rm o})$, $\rho_j=G_j/\sum_{\ell=1}^P G_\ell$, and the finite-sample approximation of the normalizing constant
\begin{equation}
    \widehat Z_{\theta, \tau}=\frac1P\sum_{j=1}^P G_j. \label{eq:normconst-approx}
\end{equation} 
This constructs a weighted empirical distribution from $s_{1:P}$. The empirical forward law $\widehat p^S_{\theta}=(1/P)\sum_j\delta_{s_j}$ assigns (uniform) mass $1/P$ per atom,
while the empirical tilted law
$\widehat q^{}_{\theta,\tau}=\sum_j\rho_j\delta_{s_j}$ assigns
mass $\rho_j$. Substituting these empirical quantities into the importance-weighting
identity~\eqref{eq:guided-identity} gives
\begin{equation}
\begin{aligned}
\widehat L_\varepsilon(\theta) =\widehat Z_{\theta,\tau}
  \sum_{j=1}^P \rho_j
  \frac{\mathds{1}(D(s_j,s^{\rm o})\leq\varepsilon)}{G_j}=\frac1P\sum_{j=1}^P
  \mathds{1}(D(s_j,s^{\rm o})\leq\varepsilon).
\end{aligned}
\label{eq:full-bank-estimator}
\end{equation}
The second equality follows from
$\rho_j=G_j/(P\widehat Z_{\theta,\tau})$.
The tilt factors therefore cancel exactly, yielding the usual Monte Carlo estimator of the ABC likelihood~\eqref{eq:estimate-abc-likelihood}. The tilt therefore leaves the likelihood estimate unchanged; it enters only through the choice of the next tolerance and of the next parameters to simulate. For retained particle $\theta_r^{(m)}$, $m= 1,...,M$, let $s_{m,1:P}$ denote its associated simulated summaries, with tilted weights $\rho_{mj}$. We compute the tilted mean squared distance from $s^{\rm o}$ over the accepted summaries,
\begin{equation}
\widetilde D_r^2(\theta_r^{(m)})
=
\frac{\sum_{j=1}^P\rho_{mj}\mathds{1}(D(s_{m,j},s^{\rm o})\leq\varepsilon_r)D(s_{m,j},s^{\rm o})^2}
     {\sum_{j=1}^P\rho_{mj}\mathds{1}(D(s_{m,j},s^{\rm o})\leq\varepsilon_r)}.
\label{eq:distance-choice}
\end{equation}

This is the estimate of
$\mathbb E_{q_{\theta,\tau}}\left(D(S,s^{\rm o})^2\mid D(S,s^{\rm o})\leq\varepsilon_r\right)$, the mean
squared distance of an accepted summary under the tilted law. Each retained particle has positive ABC weight, so at least one of its summaries lies within
$\varepsilon_r$ of $s^{\rm o}$ and~\eqref{eq:distance-choice} is well defined. Furthermore, for every retained particle, \eqref{eq:distance-choice}
lies between the smallest and the unweighted mean of the squared distances of its accepted summaries. The lower and upper bounds are approached as $\tau\to0$ and $\tau\to\infty$, respectively, so
$\tau$ sets how aggressively the tolerance decreases. The next squared tolerance is the median across the $M$ retained particles,
$\varepsilon_{r+1}=\operatorname{median}_{1\leq m\leq M}\widetilde D_r(\theta_r^{(m)})$. In addition to this tolerance update,
$\widehat Z_{\theta,\tau}$~\eqref{eq:normconst-approx} guides the parameter proposal, as described
next.

\subsection{Parameter proposal}
\label{sec:lookahead-proposal}

Proposition~\ref{prop:normalizer-abc} expresses $Z_{\theta,\tau}$
as an average of ABC likelihoods over a Rayleigh distribution of
tolerances. For fixed $\tau$, we use $\widehat Z_{\theta,\tau}$ in \eqref{eq:normconst-approx}
as a score for a guided parameter proposal, so that the next round's simulator calls are concentrated on parameters with high average ABC compatibility (Proposition~\ref{prop:normalizer-abc}).

For probability densities $q$ and $p$ with $q(s)=0$ wherever $p(s)=0$, the
R\'enyi-2 divergence is $D_2(q\|p)=\log\int(q(s)/p(s))^2p(s)\rd s$
\citep{van2014renyi}. For the tilted law~\eqref{eq:etd},
$q_{\theta,\tau}/p^S_\theta=G_\tau/Z_{\theta,\tau}$ and
$G_\tau^2=G_{\tau/\sqrt2}$, so
$D_2(q_{\theta,\tau}\|p^S_\theta)=\log(Z_{\theta,\tau/\sqrt2}/Z_{\theta,\tau}^2)$.
The following result relates the free energy and this divergence to ABC
acceptance at a fixed tolerance.
\begin{theorem}
\label{thm:free-energy-abc}
For every $\theta$, $\tau>0$ and $\varepsilon\geq0$, the free energy
$F_\theta(\tau)$ gives the upper bound
\begin{equation}
L_\varepsilon(\theta)
\leq
\min\left(
1,\exp\left(\frac{\varepsilon^2}{2\tau^2}-F_\theta(\tau)\right)
\right). \label{eq:theorem-ub}
\end{equation}
A lower bound is obtained in terms of the R\'enyi divergence $D_2(q_{\theta,\tau}\|p^S_\theta)$. Let $\eta
=
1-e^{-\varepsilon^2/(2\tau^2)}/Z_{\theta,\tau}$. If $\eta>0$, then
\begin{equation}
L_\varepsilon(\theta)
\geq
\frac{\eta^2}
{\eta^2+\exp(D_2(q_{\theta,\tau}\|p^S_\theta))-1}.
\label{eq:theorem-lb}
\end{equation}
\end{theorem}
The upper bound shows that a small normalizing constant limits ABC acceptance at the current tolerance. The lower bound applies once $\varepsilon^2>2\tau^2F_\theta(\tau)$,
and it is stronger when the tilted law is close to the simulator-induced law
in R\'enyi-2 divergence. Together with Proposition~\ref{prop:normalizer-abc},
this motivates using $\widehat Z_{\theta,\tau}$ as a guide for parameter
proposals. Section~\ref{sec:tau-calibration} chooses $\tau$ to control the
divergence in the lower bound.

At round $r>1$, consider the weighted particle system
$(\theta_{r-1}^{(1:M)},\omega_{r-1}^{(1:M)})$ from the previous round,
together with
$\widehat Z_{r-1}^{(m)}
=\widehat Z_{\theta_{r-1}^{(m)},\tau}$,
$m=1,\ldots,M$. We define the ancestor probabilities as
\begin{equation}
a_{r-1}^{(m)}
=
\frac{
\omega_{r-1}^{(m)}\widehat Z_{r-1}^{(m)}
}{
\sum_{\ell=1}^{M}
\omega_{r-1}^{(\ell)}\widehat Z_{r-1}^{(\ell)}
}.
\label{eq:lookahead-ancestor-weights}
\end{equation}
Here, $\omega_{r-1}^{(m)}$ is the current normalized ABC particle
weight, while $\widehat Z_{r-1}^{(m)}$ is its estimated average
compatibility score. Selecting an ancestor according to these
probabilities and applying the Gaussian perturbation kernel gives
the marginal proposal density
\begin{equation}
q_r^{\rm T}(\theta)
=
\sum_{m=1}^{M}
a_{r-1}^{(m)}
\phi_p\left(
\theta\mid\theta_{r-1}^{(m)},\Sigma_{r-1}
\right),
\label{eq:lookahead-proposal}
\end{equation}
where the superscript $\mathrm T$ denotes tilting. We use this proposal density instead of~\eqref{eq:smc-proposal}. Here,  $\Sigma_{r-1}$ is twice the covariance of the previous particles weighted by
$a_{r-1}^{(1:M)}$, which reduces to the choice of Section~\ref{sec:abc-smc} when
$a_{r-1}=\omega_{r-1}$. Combining the likelihood estimator~\eqref{eq:full-bank-estimator} with this proposal gives the ABC--SMC weights
\begin{equation}
\omega_r^{(m)}
\propto
\widehat L_{\varepsilon_r}(\theta_r^{(m)})
\frac{
\pi\left(\theta_r^{(m)}\right)
}{
q_r^{\rm T}\left(\theta_r^{(m)}\right)
}.
\label{eq:lookahead-complete-weight-unnormalized}
\end{equation}
The scale $\tau$ therefore controls both the tolerance update and the parameter guidance. The next section develops an automatic
procedure for selecting this scale.

\subsection{Calibration of the tilting strength}
\label{sec:tau-calibration}

For a finite sample $s_{1:P}$, small values of $\tau$ can concentrate
the empirical tilt on a single simulated summary. To see this, let
$D_{(1)}\leq\cdots\leq D_{(P)}$ denote the ordered distances
$D(s_j,s^{\rm o})$.
The largest normalized weight is
\begin{equation}
\label{eq:largest-weight}
\rho_{(1)}
=
\left(
1+\sum_{j=2}^P
\exp\left(-\frac{D_{(j)}^2-D_{(1)}^2}{2\tau^2}\right)
\right)^{-1},
\end{equation}
which approaches one when $D_{(j)}^2-D_{(1)}^2\gg\tau^2$ for every $j\geq2$.
We measure weight concentration using the normalized effective
sample size (ESS),
\begin{equation}
\label{eq:empirical-ess}
R_P(s_{1:P};\tau)
=
\frac{\mathrm{ESS}(s_{1:P};\tau)}{P}
=
\frac{1}{P\sum_{j=1}^P\rho_j(\tau)^2}
=
\frac{\left(\sum_{j=1}^P G_j\right)^2}
     {P\sum_{j=1}^P G_j^2}.
\end{equation}
This quantity lies in $[1/P,1]$, approaching $1/P$ when one summary
dominates and equating one when the weights are uniform. For parameter values compatible with $s^{\rm o}$, we would
like the tilting weights to remain sufficiently diffuse rather than
concentrating on a single sample.
We therefore seek a tilted distribution
$\widehat q_{\theta,\tau}$ that does not diverge too far from $\widehat p^S_\theta$ at such parameter
values. We quantify this using the R\'enyi-2 divergence. For the empirical tilted and forward distributions, the corresponding
discrete expression gives $D_2(\widehat q_{\theta,\tau}\|\widehat p^S_\theta)
=
\log\left(P\sum_{j=1}^P\rho_j(\tau)^2\right)
=
-\log R_P(s_{1:P};\tau)$. For any target $\rho_{\rm ESS}\in(0,1)$, $R_P(s_{1:P};\tau)\geq\rho_{\rm ESS}
\Longleftrightarrow
D_2(\widehat q_{\theta,\tau}\|\widehat p^S_\theta)
\leq-\log\rho_{\rm ESS}$. We use
$\rho_{\rm ESS}=1/2$, corresponding to a divergence bound of $\log2$.

We calibrate $\tau$ once using PPS and keep it fixed
throughout ABC--SMC. After training the summary network on $M_{\rm PPS}$
prior-predictive samples, we summarize the corresponding trajectories and
compute their distances to the observed summary,
$d_m=D(s^{(m)},s^{\rm o})$, $m=1,\ldots,M_{\rm PPS}$. Let
$\widehat\varepsilon_\alpha^{\rm pilot}$ denote the empirical
$\alpha$-quantile of $d_{1:M_{\rm PPS}}$, and define the pilot-accepted index set $\widehat{\mathcal A}_\alpha
=
\left\{
m:d_m\leq\widehat\varepsilon_\alpha^{\rm pilot}
\right\}.$
This provides a rough prior-predictive screen for parameters that can generate
summaries near $s^{\rm o}$. We require the resulting set to be sufficiently
populated for stable calibration; a sparsely populated set would indicate
limited prior-predictive coverage near the observation. For every $m\in\widehat{\mathcal A}_\alpha$, generate a fresh sample $s_{1:P}^{(m)}
\overset{\rm iid}{\sim}
p_{\theta^{(m)}}^S$. For each candidate $\tau$, compute
$R_P(s_{1:P}^{(m)};\tau)$, and define $R_{\rm med}(\tau)
=
\operatorname{median}
\left(
R_P(s_{1:P}^{(m)};\tau):
m\in\widehat{\mathcal A}_\alpha
\right)$. The following monotonicity result makes the calibration straightforward.
\begin{proposition}[Monotonicity]
\label{prop:monotone-rhat}
For the exponential tilt, each
$R_P(s_{1:P}^{(m)};\tau)$ is nondecreasing in $\tau>0$. Consequently,
$R_{\rm med}(\tau)$ is also nondecreasing.
\end{proposition}

We select $\widehat\tau
=
\min\left\{
\tau>0:
R_{\rm med}(\tau)\geq \rho_{\rm ESS}
\right\}$ with $\rho_{\rm ESS}=1/2$. Selecting the smallest admissible scale retains the strongest tilt
subject to this concentration constraint and avoids the
large-$\tau$ regime in which $\widehat Z_{\theta,\tau}\approx1$, when the ancestor
probabilities reduce to the ABC weights, and the proposal reverts to that of
forward ABC--SMC. Proposition~\ref{prop:monotone-rhat} makes the calibration a
one-dimensional monotone threshold problem.

\section{Simulation studies}
\label{sec:simulation-studies}

Section~\ref{sec:stability} examines how the time step and the numerical scheme
affect the summary statistics and the forward ABC--SMC posterior.
Section~\ref{sec:simul-tilting} investigate the impact of tilting by comparing tilted and forward ABC--SMC with the same
numerical scheme, while Section~\ref{sec:combined} combines tilting and splitting
on the NF-$\kappa$B model. For an inferred parameter vector of dimension $p$, we
compare a posterior approximation $\widehat\pi$ with a reference posterior $\widehat\pi^{\textrm{ref}}$ through
the standardized marginal Wasserstein error
\begin{equation}
\mathcal E(\widehat\pi)
=\sqrt{\sum_{k=1}^{p}
\left(\frac{W_1(\widehat\pi_k,\widehat\pi_k^{\mathrm{ref}})}{\sigma_k^{\mathrm{ref}}}\right)^{2}},
\label{eq:wasserstein}
\end{equation}
where $W_1$ is the one-dimensional Wasserstein distance, and
$\widehat\pi_k^{\mathrm{ref}}$ and $\sigma_k^{\mathrm{ref}}$ are the $k$th marginal
of the reference posterior and its standard deviation, respectively. For summary
distributions, $\mathcal E$ is defined in the same way with marginal summary
distributions in place of marginal posteriors. The numerical solvers and
ABC--SMC algorithms are implemented in C++, and the summary networks are trained in Python using PyTorch Lightning. Computations were performed on the COSMOS high-performance computing cluster at
LUNARC, Lund University, Sweden.

\subsection{Inferential stability}
\label{sec:stability}
We now assess the robustness of both the distribution of the summary statistics and the ABC posterior they induce over discretization time steps
and numerical schemes. For
Hodgkin--Huxley, we compare summary statistics of trajectories produced by numerical schemes on a coarse-grid with those obtained from a fine-grid EuM reference, and then
examine whether the resulting differences propagate to the ABC posterior. For
NF-$\kappa$B, where the summaries are learned rather than manually chosen, we
compare the distributions of the summaries produced by EuM and NDN over a range of time steps against a fine-grid reference, and then
repeat inference at a subset of those time steps. Wherever a
learned summary map is used, it is trained once on fine-grid EuM trajectories and
held fixed, so that repeating ABC--SMC over progressively coarser integration
time steps isolates the effect of the discretization.
 
All ABC--SMC experiments use $10{,}000$ particles and $P=50$ simulations per
proposed parameter, terminate when the acceptance rate falls below $1.5\%$, and
are repeated independently five times per configuration. Throughout, the objective is to determine how robust is a numerical scheme in terms of simulation and inference, and, in particular, how far the
integration time step can be increased without negatively impacting the summaries
or the resulting posterior.

\subsubsection{Stochastic Hodgkin--Huxley}
\label{subsec:SHH}

We consider the stochastic Hodgkin--Huxley model described in Appendix~\ref{sec:appendix-SHH} with state
$(V,m,h,n)$ and true conductances
$(g_{\mathrm{Na}},g_{\mathrm{K}},g_{\mathrm{L}})=(50,5,0.3)$,
with $g_{\mathrm{L}}$ fixed.
Priors are $g_{\mathrm{Na}}\sim\mathcal{U}(0.5,80)$ and
$g_{\mathrm{K}}\sim\mathcal{U}(10^{-4},15)$.
Summary statistics follow \cite{tejero-cantero2020sbi}: spike count,
the mean and standard deviation of the resting potential, and the first
four moments of $V$ (seven statistics in total).
Because the diffusion coefficient is diagonal, the Milstein
correction reduces to a one-dimensional It\^{o}--Taylor term with no
L\'{e}vy-area approximation, providing an additional numerical scheme considered here.

We simulate $10{,}000$ paths at the true conductances, with
$N_m=N_h=N_n=200$. The fine-grid step is $h_{\mathrm{ref}}=10^{-4}$, for which
the Brownian increments are summed to obtain increments for
$h\in\{0.01,0.02,0.05,0.1,0.2,0.5\}$. For each statistic, we compute the median
absolute error against the paired reference path over the $10{,}000$ paths
(Appendix~\ref{app:hh-res}, Figure~\ref{fig:hh-summary-error}). Strang splitting gives the
smallest errors up to $h=0.1$, followed by LT, and both splitting schemes at
$h=0.05$ are at least as accurate as EuM at $h=0.01$ for all seven statistics.
For $h\geq0.2$, LT gives the smallest errors for most statistics, whereas EuM
deteriorates sharply. Split Milstein uses the same componentwise
splitting but solves the one-dimensional gating SDEs with a Milstein step
instead of the Lamperti splitting. It is less accurate than EuM at $h=0.01$,
comparable up to $h=0.1$, and more stable only at the coarsest steps. The gain
of the splitting schemes therefore comes from the Lamperti splitting of the
one-dimensional SDEs, whose subproblems are solved exactly, rather than from a
higher-order discretization of the noise. 

\begin{figure}[!t]
    \centering
    \includegraphics[width=.9\linewidth]
    {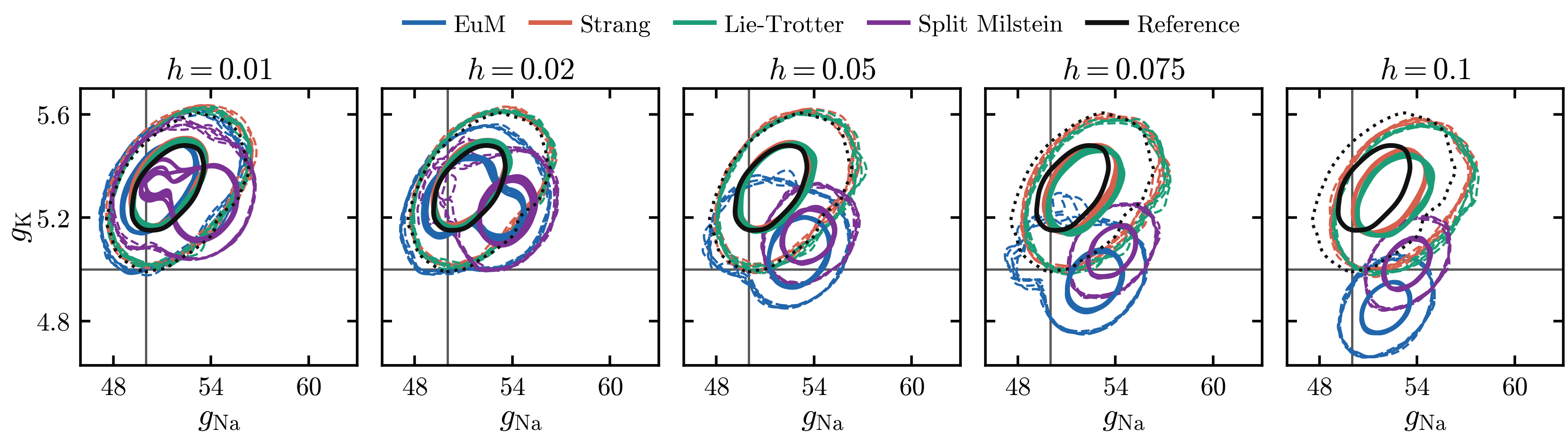}
\caption{
Hodgkin--Huxley inferential stability across simulation time steps, for
$h\in\{0.01,0.02,0.05,0.075,0.1\}$. Contours show posteriors for
$(g_{\mathrm{Na}},g_{\mathrm K})$ from five independent forward ABC-SMC runs per method and
timestep. Solid and dashed contours are $50\%$ and $90\%$ HPD
regions. Gray lines mark the ground truth parameter values.
}
    \label{fig:hh-inference-stability}
\end{figure}

Next, we examine whether the improvement in summary preservation by the splitting schemes translates
into inferential stability. A reference synthetic voltage trajectory is generated on
$[0,150]$ using EuM at $h_{\mathrm{ref}}=10^{-4}$, with the same configuration. We then run ABC--SMC independently
five times for EuM, Strang, LT, and Split Milstein at
$h\in\{0.01,0.02,0.05,0.075,0.1\}$, and obtain a reference posterior with EuM at
$h_{\rm ref} =0.005$. Figure~\ref{fig:hh-inference-stability} shows the resulting marginal
posteriors for $(g_{\mathrm{Na}},g_{\mathrm K})$. At $h=0.01$ the EuM, Strang
and LT posteriors are consistent and close to the reference, while
Split Milstein is already displaced toward larger $g_{\mathrm{Na}}$. All four
methods drift as the timestep grows, but they drift differently. In terms of
the Wasserstein error $\mathcal E(\hat \pi)$ averaged over the five runs, the displacement
at $h=0.1$ is $3.36$ for EuM and $2.30$ for Split Milstein, against $0.52$ for
Strang and $0.69$ for LT. For EuM and Split Milstein, the drift is concentrated in $g_{\mathrm{K}}$ at $h = 0.1$ and it carries the
posterior off the reference: their $90\%$ highest posterior density (HPD) regions then retain only $2\%$
and $5\%$ of the reference posterior mass, and their $50\%$ regions are
already disjoint from the reference's at $h=0.05$. For Strang and LT instead, the drift
is concentrated in the $g_{\mathrm{Na}}$ direction, but their $90\%$ HPD regions still contain $85\%$ and $81\%$ of the reference mass
at $h=0.1$. The EuM posterior also contracts as it drifts, its posterior
standard deviation for $g_{\mathrm K}$ falling from $0.136$ at $h=0.01$ to
$0.088$ at $h=0.1$; the coarse-step EuM posterior is therefore confidently
wrong rather than merely diffuse. Thus, the improved preservation of voltage
summaries under splitting also leads to greater stability of the induced ABC
posterior. This behavior is consistent with the diagonal diffusion structure:
coordinate-wise updates introduce no cross-coordinate noise coupling, allowing
the splitting schemes to exploit the exact (conditional) flows for the voltage
ODE and the CASR structure of the gating SDEs, without an associated spurious
drift.

\subsubsection{NF$\kappa$B}
We consider the 12-species NF-$\kappa$B CLE of
Appendix~\ref{sec:appendix-nfkb}, fixing
$T_{\mathrm{NF}\kappa\mathrm{B}}=0.08$ and inferring
$\theta=(k_{c1a},c_{5a},k_{b,\mathrm{A20}},\mathrm{dose})$.
The ground truth is
$\theta^{\mathrm{o}}=(0.074,2.2\times10^{-5},1.8\times10^{-3},1)$,
following  \cite{swallow2026bayesian}. The prior specification is
$k_{c1a}\sim\mathcal U(0.01,0.3)$,
$c_{5a}\sim\mathcal U(10^{-5},4\times10^{-4})$,
$k_{b,\mathrm{A20}}\sim\mathcal U(5\times10^{-4},5\times10^{-3})$,
and $\mathrm{dose}\sim\mathcal U(0.3,1.8)$. Reference synthetic data are generated with EuM at $h=5\times10^{-4}$ on $[0,200]$ at sampling rate $\Delta=5$, observing all coordinates except $\mathrm{NI}_{\mathrm p}$ without measurement noise.
\begin{figure}[!t]
    \centering
    \includegraphics[width=.8\linewidth]{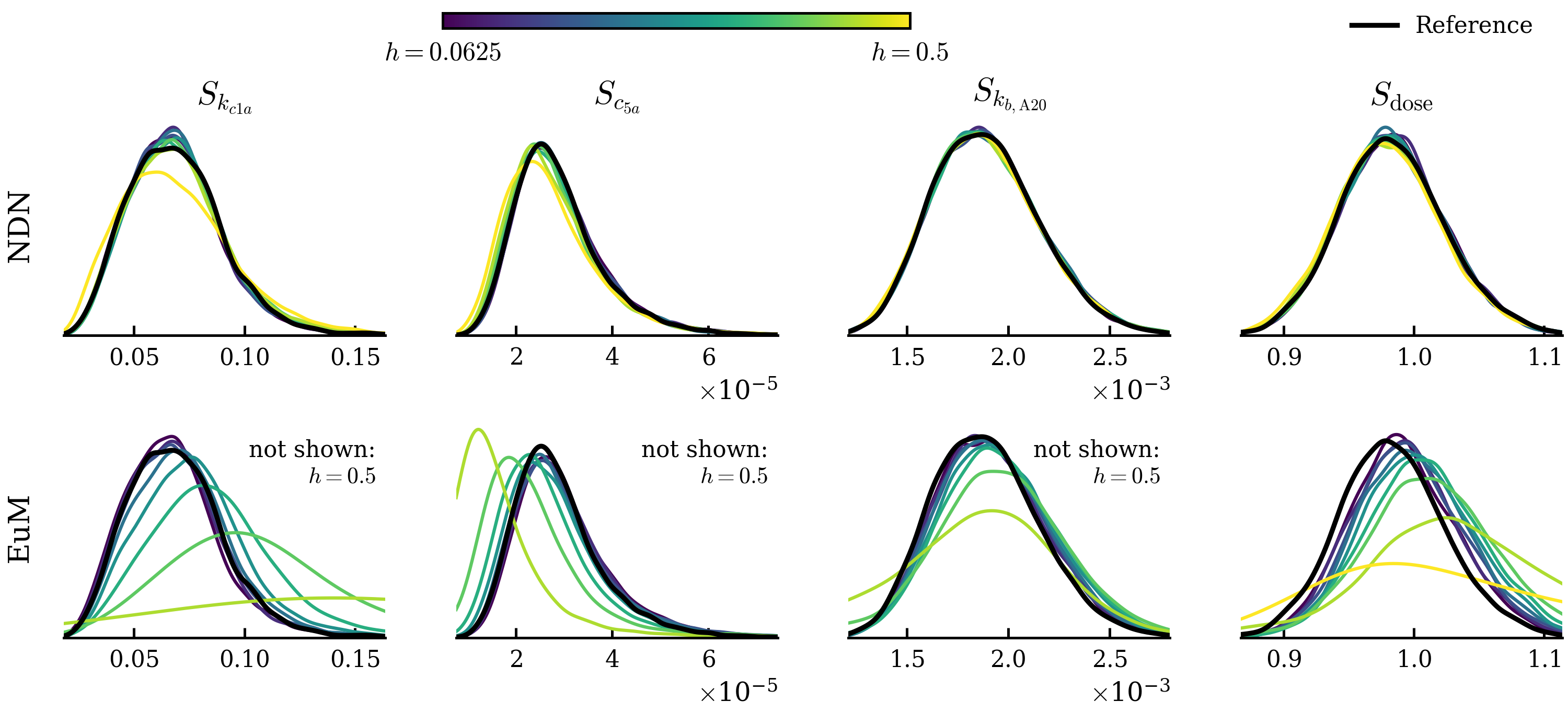}
    \caption{
NF-$\kappa$B learned-summary stability at $\theta^{\mathrm{o}}$.
Marginal summary densities under NDN (top) and EuM (bottom).
Colors indicate increasingly coarse time steps. The EuM $h=0.5$ densities are not shown in the first three
columns because they lie outside the plotted range.
}
    \label{fig:nfkb-summary-stability}
\end{figure}

We first check whether the discretization distorts the summaries,
and then check whether it distorts the posterior. For each scheme
and time step, we simulate $10{,}000$ paths at
$\theta^{\mathrm{o}}$ and compute their summaries.
Figure~\ref{fig:nfkb-summary-stability} compares the marginal
summary distributions with an EuM reference at
$h_{\mathrm{ref}}=5\times10^{-4}$. The distributions of the NDN-generated summaries remain close to the reference across the entire grid. At coarser steps, EuM produces larger shifts and changes in spread;
at $h=0.5$, its first three marginal summary distributions lie outside the plotted range.

\begin{figure}[!t]
    \centering
    \includegraphics[width=.8\linewidth]
    {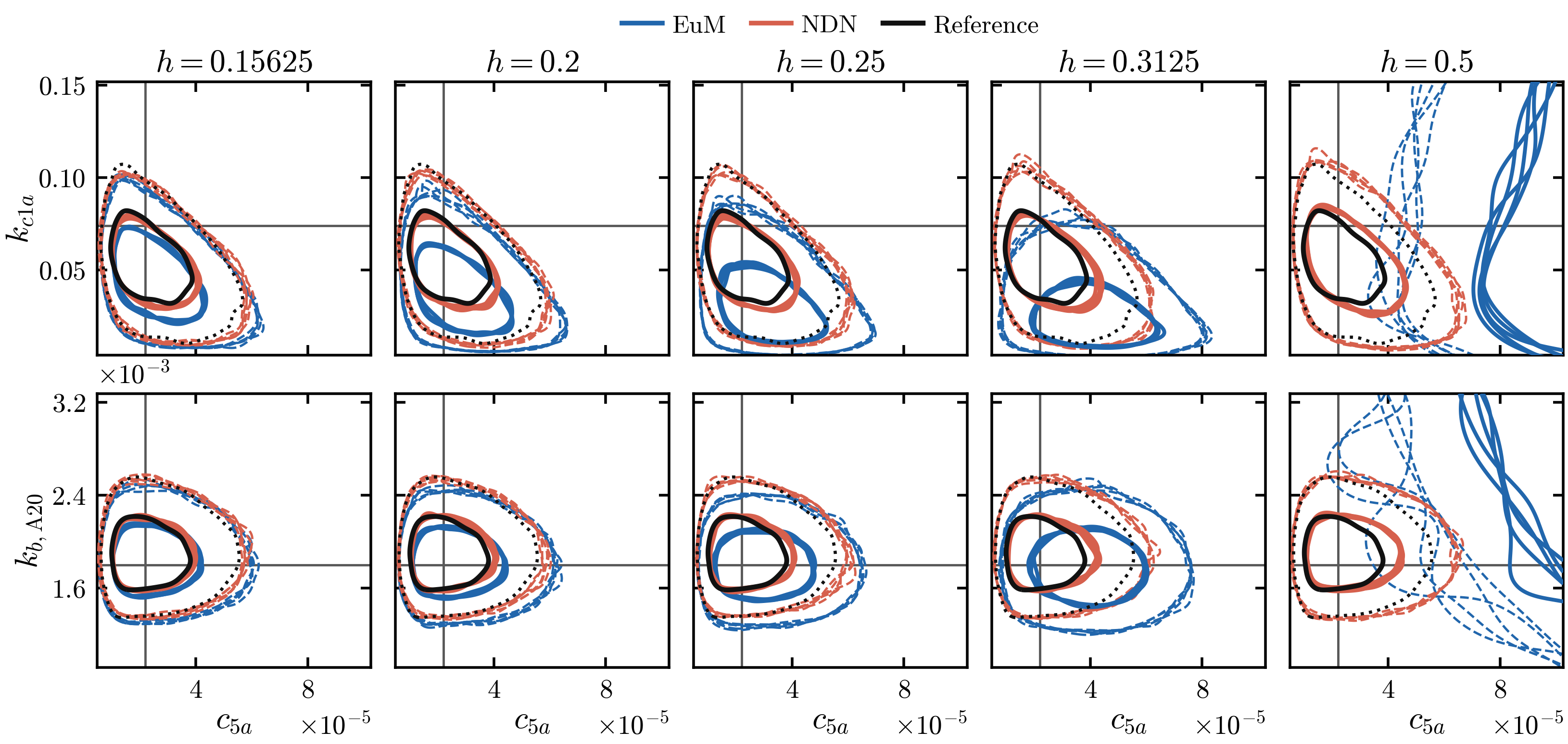}
    \caption{
NF$\kappa$B inferential stability across discretization levels. Contours show
two-dimensional marginal posteriors for five independent forward ABC--SMC runs per
method and time step. Solid and dashed contours are $50\%$ and
$90\%$ HPD regions. Gray lines mark
the true parameter values.
}
    \label{fig:nfkb-inference-stability}
\end{figure}

We next examine whether these differences in summary statistics propagate to the forward ABC--SMC posterior. We obtain a
reference posterior at $h=0.005$. Figure~\ref{fig:nfkb-inference-stability}
shows the resulting marginal posterior regions for $(c_{5a},k_{c1a})$ and
$(c_{5a},k_{b,\mathrm{A20}})$. The NDN posteriors stay close to
the reference throughout,
with Wasserstein error $\mathcal E(\hat \pi)$ rising only from $0.18$ to $0.39$ across the
range; EuM begins at $0.58$ at the finest time step and degrades monotonically to
$1.87$ at $h=0.3125$. Since the reference is itself obtained using EuM at $h=0.005$, this result is not an artifact of the comparison: the NDN posterior at $h=0.5$ is closer to
the fine-grid EuM posterior than that of EuM at $h=0.15625$. At $h=0.5$, EuM doesn't contract: its posterior standard deviations reach
$82\%$ of the prior's, against $19\%$ for NDN and $17\%$ for the reference. 

\subsubsection{Lotka--Volterra}
\begin{figure}[!t]
    \centering
    \includegraphics[width=.8\linewidth]{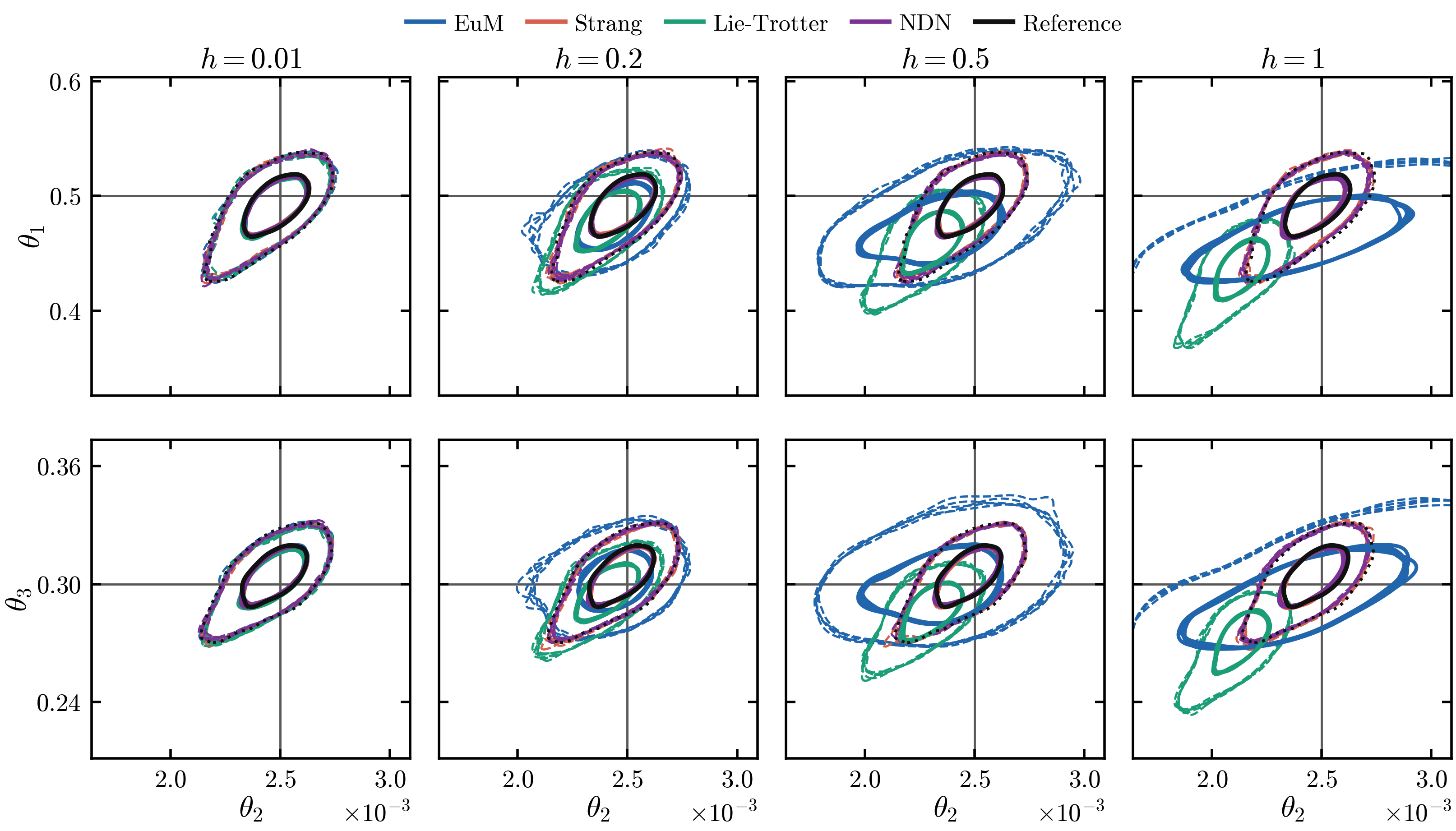}
    \caption{%
Lotka--Volterra numerical stability experiment. Marginal posterior
regions are shown for $(\theta_2,\theta_1)$ (top) and
$(\theta_2,\theta_3)$ (bottom) at
$h=\in\{0.01,0.2,0.5,1\}$. Inner solid contours denote 50\% HPD regions, while
outer dashed colored and dotted black contours denote 90\% HPD regions.
Gray lines mark the true parameter values.}
    \label{fig:lv_main}
\end{figure}
We consider the two-dimensional Lotka--Volterra CLE given in Appendix~\ref{app:lv-sde} with initial
condition $(100,100)$ and inferred parameter vector
$\theta=(\theta_1,\theta_2,\theta_3)$, with ground truth
$(0.5,0.0025,0.3)$. Reference synthetic data are generated on $[0,100]$ at
observation spacing $\Delta=2$, with full observation and no
measurement noise. The prior specification is
$\theta_1\sim\mathcal U(0.1,1)$,
$\theta_2\sim\mathcal U(5\times10^{-4},10^{-2})$, and
$\theta_3\sim\mathcal U(0.05,0.8)$.
We compare EuM, Strang, LT, and NDN splitting at $h\in\{0.01,0.2,0.5,1\}$. We take a high-resolution EuM run at $h_{\rm ref}=2\times 10^{-4}$ as reference.

Figure~\ref{fig:lv_main} shows the two-dimensional marginal posteriors
for $(\theta_2,\theta_1)$ and $(\theta_2,\theta_3)$. At $h=0.01$, all four
methods are close to the reference, with Wasserstein error
$\mathcal E(\hat 
\pi)$ less than $0.14$. As the time step increases, the EuM posterior
progressively broadens and shifts, reaching $\mathcal E(\hat \pi)=1.25$ at $h=0.5$ and
$2.42$ at $h=1$. LT splitting \mbox{reaches $\mathcal{E}(\hat \pi) = 1.00$ already at} $h=0.2$ and $4.42$ at $h=1$. For this model, LT coordinate-wise splitting is thus not merely less accurate than  Strang, but also than EuM. In contrast, the Strang and NDN posteriors remain
indistinguishable from the reference throughout. These results show that the symmetric splitting schemes preserve the
inferential target at substantially coarser resolution than EuM. 

Across the three inferential experiments, the splitting schemes remain stable over a substantially wider range of time steps
than EuM. Symmetric coordinate-wise splitting performs well for the
Hodgkin--Huxley and Lotka--Volterra models, where the
off-diagonal diffusion coupling is weak or absent, whereas NDN remains
stable for the more strongly coupled NF-$\kappa$B system. 

\subsection{Tilted SBI}
\label{sec:simul-tilting}
We compare forward and tilted ABC--SMC on the Lotka--Volterra, Repressilator and
NF-$\kappa$B models, with both methods using the same splitting scheme. For each model, $\tau$ is calibrated as in
Section~\ref{sec:tau-calibration} with $P=50$, using the prior-predictive
parameters whose simulated summaries are closest to the observed summary:
$500$ for Lotka--Volterra and NF-$\kappa$B, and $100$ for the Repressilator.
The resulting values of $\widehat\tau$ are reported below.
Both methods use $10{,}000$ particles, sets of $P=50$ simulations and the
tolerance update of Section~\ref{sec:tilted-sbi}, which for forward ABC--SMC is
its limit as $\tau\to\infty$. We perform five independent runs of each method and
report $\mathcal E(\hat \pi)$~\eqref{eq:wasserstein} against the number of simulator calls,
using forward ABC--SMC run as reference.

\subsubsection{Lotka--Volterra}

We consider one-parameter inference for the two-dimensional Lotka--Volterra CLE, fixing
$(\theta_1,\theta_3)=(0.5,0.3)$ and inferring
$\theta_2^{\mathrm{o}}=0.0025$ under the prior
$\theta_2\sim\mathcal U(5\times10^{-4},10^{-2})$. We assume both components are observed with independent Gaussian measurement noise of standard deviation $10$. The neural
summary map is trained on $300$K PPS, with calibrated tilting scale  $\widehat\tau=0.0194$.

\begin{figure}[t]
    \centering
    \includegraphics[width=.9\linewidth]{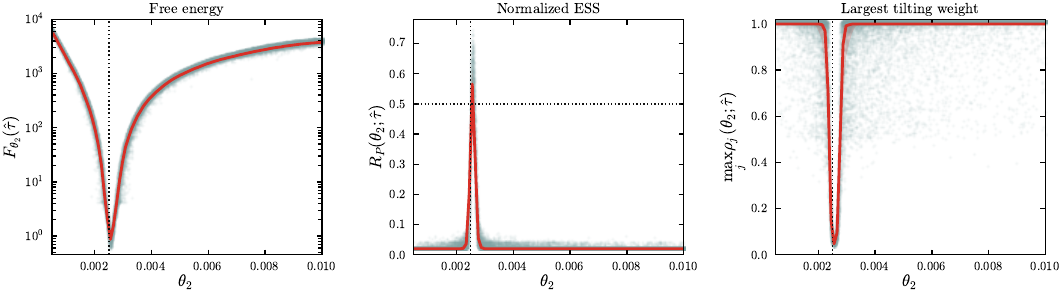}
    \caption{Free energy, normalized ESS, and largest normalized tilting weight at the calibrated scale $\widehat \tau$ for the Lotka--Volterra model. Gray points denote individual draws; red curves and bands show the median and interquartile ranges. The vertical dotted lines mark
    $\theta_2^{\mathrm{o}}$, and the horizontal dotted line marks the
    calibration target $R_P=0.5$.
    }
    \label{fig:lv-tilting-mechanism}
\end{figure}

At the calibrated scale, we independently draw $50{,}000$ parameters from the prior and compute the empirical free energy, normalized ESS, and largest normalized tilting weight for each parameter. Figure~\ref{fig:lv-tilting-mechanism} illustrates the results.
The free energy is sharply minimized near the true parameter, while
$R_P(\theta_2;\widehat\tau)$ is maximized in the same narrow region.
Away from this region, $R_P$ approaches its lower bound $1/P=0.02$ and
$\max_j\rho_j$ approaches one, indicating that almost the entire tilting mass
is concentrated on one element. Near the true parameter, the tilting weights are substantially less concentrated, so more summaries contribute to the tilted tolerance statistic~\eqref{eq:distance-choice}. Thus, the calibration provides a strong parameter signal: parameters compatible with the observation have low free energy and nondegenerate tilting weights, whereas incompatible parameters have high free energy and tilting weights dominated by a single element.

\begin{figure}[t]
    \centering
    \includegraphics[width=\linewidth]{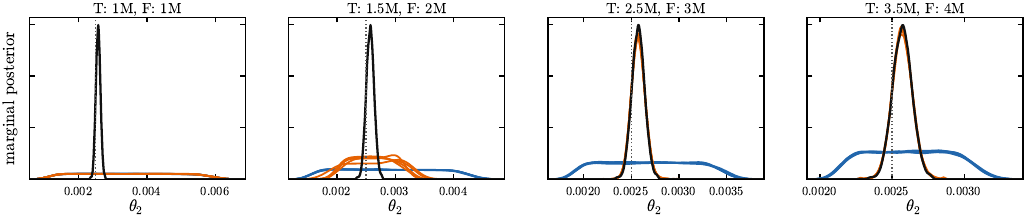}
    \caption{
    Lotka--Volterra posterior contraction as a function of the number of simulations. Blue and orange curves denote five independent forward
    and tilted ABC--SMC runs, respectively; the reference posterior is shown in black. Dotted lines mark the true parameter. Panel titles report the number of simulations, in millions, by the tilted (T) and forward (F) methods. 
    }
    \label{fig:lv-tilted-contraction}
\end{figure}

We next compare forward and tilted ABC--SMC during the initial
contraction phase. Figure~\ref{fig:lv-tilted-contraction} shows their marginal posteriors as a function of the number of simulations. Panel titles report the cumulative number of simulations at the end of the selected rounds for the tilted (T) and forward (F) methods. Since posterior populations are compared only after a round has finished, the simulation counts do not typically coincide between methods. In the final three comparisons, the displayed forward populations use $0.5$M more simulations than their tilted counterparts. After $1$M simulations, the median errors $\mathcal E(\widehat\pi)$ are
$19.67$ and $19.69$ for tilted and forward ABC--SMC, respectively. After that, they separate sharply: the tilted median errors
at $1.5$, $2.5$ and $3.5$M calls are $3.69$, $0.059$ and $0.023$, against
$9.84$, $5.14$ and $2.81$ for forward at $2$, $3$ and $4$M. Forward ABC--SMC
first attains these tilted accuracies at approximately $4$M, $10$M and $13.5$M
calls, so the tilted sampler reaches the same accuracy with $2.7$, $4.0$ and
$3.9$ times fewer simulator calls.

\subsubsection{Repressilator}
We refer to Appendix~\ref{app:repr-sde} for a full description of the 6 dimensional Repressilator model via the CLE, the CASR structure and the Lamperti-based splitting method used for simulation. Here, we fix $(\alpha_0,K,\gamma)=(1,20,1)$ and infer $\theta=(\alpha,\beta,n)$ with ground truth $\theta^{\mathrm{o}}=(1000,5,2)$. We assume that only $(P_1,P_2,P_3)$ are observed with Gaussian measurement noise
of standard deviation $5$. The prior specification is
$\alpha\sim\mathcal U(0,10000)$,
$\beta\sim\mathcal U(0,40)$, and
$n\sim\mathcal U(0,40)$. We train the neural summary network on $1$M PPS generated under these wide priors. The calibrated tilting scale
is $\widehat\tau=0.1472$.

\begin{figure}[!t]
    \centering
    \includegraphics[width=.8\linewidth]
    {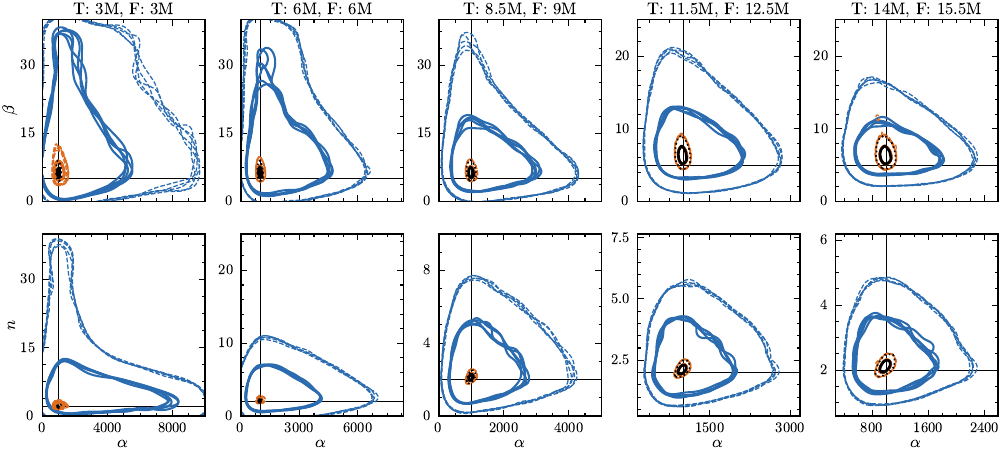}
    \caption{
    Repressilator posterior contraction.
    Rows show marginal posteriors for $(\alpha,\beta)$ and
    $(\alpha,n)$. Blue and orange contours denote five independent forward
    and tilted ABC--SMC runs, respectively; black contours show the reference posterior. Solid and dashed contours denote
    50\% and 90\% HPD regions, respectively, and the gray lines mark the
    true parameter values. Panel titles report the median simulators calls, in millions, used by the tilted (T) and forward (F) runs.
    }
    \label{fig:rep-tilted-contraction}
\end{figure}

Figure~\ref{fig:rep-tilted-contraction} shows a pronounced acceleration
in posterior contraction across five independent runs. The tilted posteriors
are concentrated near the reference after only $3$M simulator calls, whereas
the forward posteriors remain substantially more broad throughout the
displayed budgets. At (approximately) paired budgets between 3M and 15M, the
median errors $\mathcal E(\widehat\pi)$ across the five forward runs are
$62.51$, $31.89$, $17.25$, $10.05$, and $7.08$, compared to 
$2.95$, $0.78$, $0.29$, $0.11$, and $0.08$, for the five tilted runs, representing reductions of
approximately $95\%$--$99\%$. Forward ABC--SMC first attains these tilted accuracies after approximately
$23$M, $30.5$M, $33.5$M, $38$M, and $41.5$M calls, requiring
$7.7$, $5.1$, $3.9$, $3.3$ times more simulations than tilted ABC-SMC. The advantage is largest early,
while the forward population is still spread over the prior, and narrows as both
methods approach the reference.

\subsubsection{NF$\kappa$B}
We consider the 12-dimensional NF-$\kappa$B CLE with the observation design of Section~\ref{sec:stability}. The prior specification is
$k_{c1a}\sim\mathcal U(0.01,1)$,
$c_{5a}\sim\mathcal U(10^{-5},6\times10^{-4})$,
$k_{b,\mathrm{A20}}\sim\mathcal U(5\times10^{-4},8\times10^{-3})$, and
$\mathrm{dose}\sim\mathcal U(0.1,3)$. These priors are wider than those in Section~\ref{sec:stability}: there, narrow
priors suffice to isolate the effect of the time step, whereas here we examine contraction from a weakly informative starting point. For simulation, we use the NDN scheme with $h=0.125$ (Appendix~\ref{sec:appendix-nfkb}). The neural summary map is trained on
$1$M PPS, with calibrated tilting scale $\widehat\tau=0.4389$.

Figure~\ref{fig:nfkb-tilted-contraction} in
Appendix~\ref{subsec:nfkb} shows substantially faster
posterior contraction under tilting. At every displayed comparison, the
tilted posterior regions are more concentrated and closer to the reference
than their forward counterparts. At (approximately) paired budgets between 3M and 13M, the median tilted errors
$\mathcal E(\widehat\pi)$ are $5.96$, $3.10$, $1.70$, $1.22$, and $0.66$,
against $18.89$, $16.43$, $14.52$, $12.91$, and $7.78$ for forward ABC--SMC, with reductions from $68\%$ to $92\%$, despite the tilted runs using fewer simulator
calls in every comparison. Forward ABC--SMC first attains these tilted accuracies after approximately
$15$M, $19$M, $22$M, $25.5$M, and $31$M calls, corresponding to reductions of
$6.0$, $4.2$, $3.4$, $3.2$, and $2.7$ times.

\subsection{Combining tilting and splitting}
\label{sec:combined}

We use the NF-$\kappa$B model, observation design, and priors from
Section~\ref{sec:simul-tilting}. We compare
forward ABC--SMC with EuM at $h=0.025$ and tilted ABC--SMC with NDN at
$h=0.125$, using $P=1$ for both. We chose the time steps for EuM and NDN to give comparable numerical accuracy, measured by averaging the trajectory mean squared error against a fine-step EuM reference over parameter draws from the prior. At the selected time steps, EuM requires approximately twice as much CPU time per trajectory as NDN. Each workflow trains
its own summary network on
$10^6$ PPS generated at its inference step size.
For NDN, we calibrate $\tau$ on the 500 closest prior-predictive parameters
using 50 summaries per parameter, giving $\widehat\tau=0.4281$. We therefore use $50$ simulated summaries per calibration parameter, but only one summary per proposed parameter during inference.

\begin{figure}[!t]
    \centering
    \includegraphics[width=.8\linewidth]{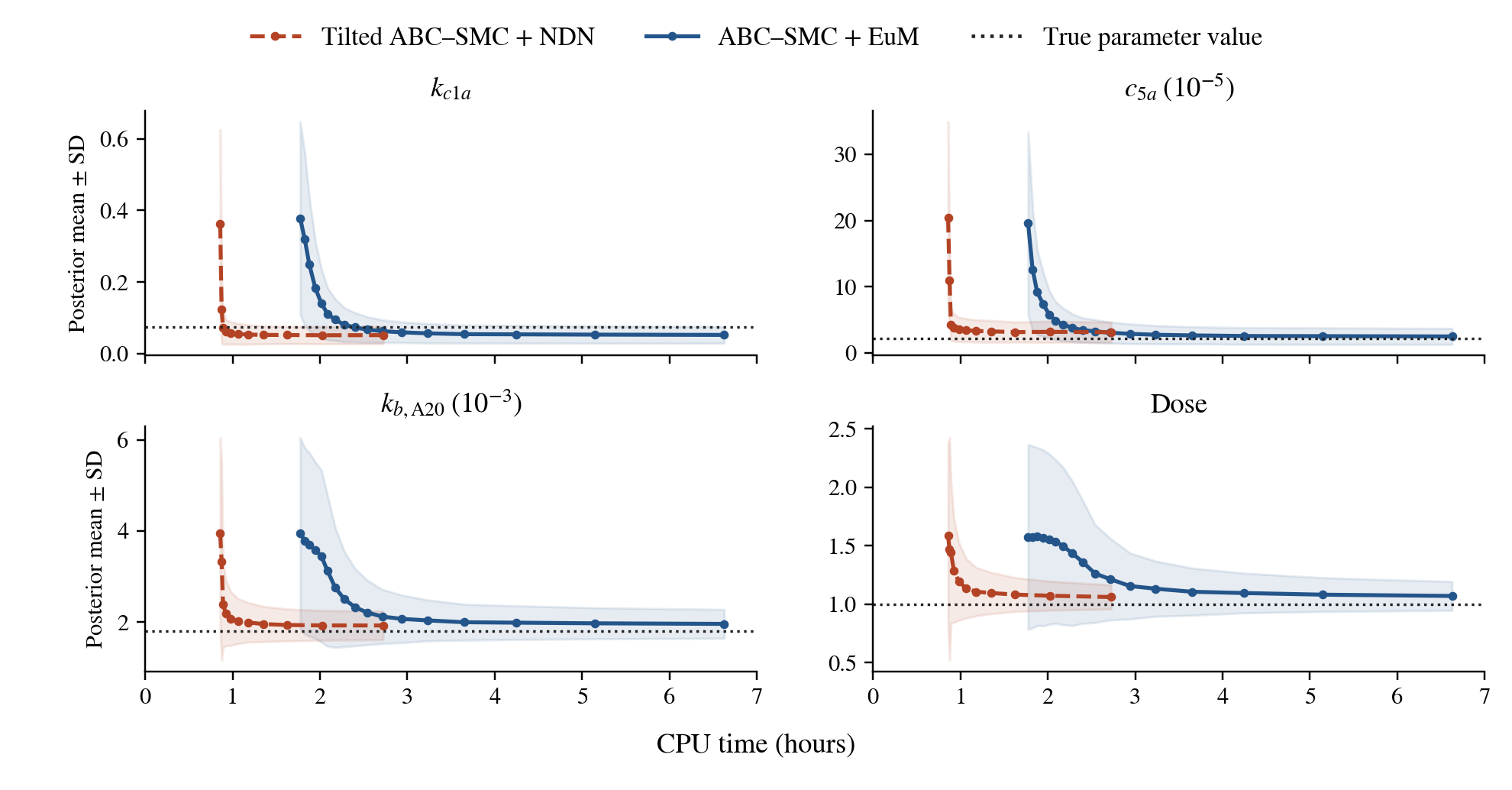}
    \caption{NF-$\kappa$B posterior means and standard deviations versus CPU
time for tilted ABC--SMC with NDN ($h=0.125$, red dashed) and forward
ABC--SMC with EuM ($h=0.025$, blue solid). Markers show the posterior means at completed
rounds, bands show the posterior standard deviation,
and dotted lines mark the true parameter values. CPU time includes prior-predictive simulation 
and inference (and tilting calibration for NDN).}
    \label{fig:nfkb-combined}
\end{figure}

Figure~\ref{fig:nfkb-combined} shows the posterior means and standard
deviations as a function of CPU time. Let $\bar\theta_{r,j}$ denote the posterior mean of parameter $j$ at
round $r$, and let $R$ be the final completed round. The mean is within
$10\%$ of its final value if $\left|\bar\theta_{r,j}-\bar\theta_{R,j}\right|
\leq 0.1\,\left|\bar\theta_{R,j}\right|$. We record
the first completed round at which all four means satisfy this
criterion. This occurs after $1.06$
CPU hours for tilted NDN and $3.65$ for forward EuM, a factor of $3.4$
including prior-predictive generation. 

Across all three models, tilted ABC--SMC contracts toward the reference using $2.7$-$7.7$ times fewer simulation calls  than  forward ABC--SMC. These results indicate that calibrated tilting concentrates
computational effort in parameter regions whose simulated summaries remain
compatible with the observed summaries, notably accelerating the algorithm.

\section{Conclusions}

Many diffusion approximations, including CLEs with conditionally linear
propensities, belong to the class of CASR diffusions introduced in this
paper: fixing all but one coordinate leaves a scalar square-root SDE
of Cox--Ingersoll--Ross type. To simulate these models, we propose two
alternative numerical splitting schemes. The first uses a Lamperti
transform whose drift and noise subproblems are exactly solvable.
The second, NDN, combines joint diffusion updates with exact
conditionally linear coordinate-wise drift flows. Composing these
subflows yields an approximate solution while avoiding the
L\'evy-area simulation required by strong higher-order It\^o--Taylor
schemes under non-commutative noise. Updating coordinates sequentially
can add a spurious drift through cross-coordinate diffusion coupling
(Theorem~\ref{thm:spurious-drift}), which the NDN scheme avoids by
updating the noise jointly. Our experiments show that these splitting
schemes can preserve oscillatory dynamics, summary distributions and
ABC posteriors at time steps where EuM was visibly biased.

For inference, we exponentially tilt the simulator-induced summary law
towards the observed summary, leaving the simulator unchanged. The
normalizing constant of the tilt is an average of ABC likelihoods over
a Rayleigh distribution of tolerances, and together with the
R\'enyi-2 divergence it bounds ABC acceptance from both sides.
Using it to weight parameters guides simulator calls towards parameters
that produce summaries compatible with the observed summary, while
the importance weights keep the ABC target unchanged. In the simulation study, tilting reaches a given posterior accuracy
with roughly three to eight times fewer simulator calls than forward
ABC--SMC on the tested models. Since our two contributions reduce
different costs, with the splitting schemes tackling the cost per
call and tilting the number of simulator calls, we can combine them:
on the 12-dimensional NF-$\kappa$B CLE, tilted ABC--SMC with NDN
stabilized the posterior means with a simulator CPU-time speed-up
of $3.4$ relative to forward ABC--SMC with EuM.

The exponential tilting construction is not specific to ABC--SMC.
Future work could explore its integration into sequential neural SBI methods, to guide simulation allocation towards parameter regions
compatible with the observed data.

\begin{appendices}

\theoremstyle{remark}
\newtheorem*{remark}{Remark}
\theoremstyle{plain}
\newcommand{\Var}{\operatorname{Var}}
\newcommand{\Cov}{\operatorname{Cov}}

\section{Pseudocode}
\label{app:pseudocode}

Algorithm~\ref{alg:tilted-abc-smc} is the tilted ABC--SMC sampler of Section~\ref{sec:tilted-sbi}; it uses the tilting scale $\widehat\tau$ produced by Algorithm~\ref{alg:tau-calibration}. Algorithms~\ref{alg:lamperti} and~\ref{alg:ndn} describe one step of the Lamperti splitting and of the NDN splitting of Section~\ref{sec:CASR}, respectively.

\begin{algorithm}
\spacingset{1}\small
\setlength{\algorithmicindent}{1.2em}
\caption{Tilted ABC--SMC}\label{alg:tilted-abc-smc}
\begin{algorithmic}[1]
\REQUIRE Observed summary $s^{\rm o}$, prior $\pi$, number of particles $M$, simulation size $P$, tilting scale $\widehat\tau$, initial tolerance $\varepsilon_1$.
\STATE Set $q_1=\pi$.
\FOR{$r=1,2,\ldots$}
  \FOR{$m=1,\ldots,M$}
    \REPEAT
      \STATE Draw $\theta\sim q_r$. For $r>1$ this means drawing an ancestor index $J$ with probability $a_{r-1}^{(J)}$ and setting $\theta\sim\mathcal N(\theta_{r-1}^{(J)},\Sigma_{r-1})$.
      \STATE Simulate $s_{1:P}\overset{\rm iid}{\sim}p^S_\theta$ and compute $\widehat L_{\varepsilon_r}(\theta)$ by~\eqref{eq:estimate-abc-likelihood}.
    \UNTIL{$\widehat L_{\varepsilon_r}(\theta)>0$}
    \STATE Set $\theta_r^{(m)}=\theta$, store the summaries $s_{m,1:P}=s_{1:P}$, and set the unnormalized weight $\omega_r^{(m)}=\widehat L_{\varepsilon_r}(\theta)\,\pi(\theta)/q_r(\theta)$.
  \ENDFOR
  \STATE Normalize $\omega_r^{(1:M)}$ and compute the acceptance rate of round $r$ (retained particles divided by proposed parameters).
  \IF{the acceptance rate is below $1.5\%$}
    \STATE \textbf{stop}
  \ENDIF
  \STATE For each $m$, compute the tilting weights $G_{mj}$, $\rho_{mj}$ of $s_{m,1:P}$, the estimate $\widehat Z_r^{(m)}$ in~\eqref{eq:normconst-approx} and the tilted squared distance $\widetilde D_r^2(\theta_r^{(m)})$ in~\eqref{eq:distance-choice}.
  \STATE Set $\varepsilon_{r+1}=\operatorname{median}_{1\le m\le M}\widetilde D_r(\theta_r^{(m)})$.
  \STATE Set $a_r^{(m)}\propto\omega_r^{(m)}\widehat Z_r^{(m)}$ as in~\eqref{eq:lookahead-ancestor-weights}, let $\Sigma_r$ be twice the $a_r$-weighted covariance of $\theta_r^{(1:M)}$, and let $q_{r+1}=q^{\rm T}_{r+1}$ be the mixture~\eqref{eq:lookahead-proposal}.
\ENDFOR
\ENSURE Weighted particles $(\theta_r^{(1:M)},\omega_r^{(1:M)})$ of the last completed round.
\end{algorithmic}
\smallskip
\footnotesize Forward ABC--SMC is recovered as $\tau\to\infty$: then $\widehat Z\equiv1$, so $a_r=\omega_r$, and $\widetilde D_r^2$ becomes the unweighted mean of the accepted squared distances.
\end{algorithm}
\begin{algorithm}
\spacingset{1}\small
\setlength{\algorithmicindent}{1.2em}
\caption{Calibration of the tilting scale}\label{alg:tau-calibration}
\begin{algorithmic}[1]
\REQUIRE Prior-predictive pairs $(\theta^{(m)},s^{(m)})_{m=1}^{M_{\rm PPS}}$, observed summary $s^{\rm o}$, pilot quantile level $\alpha$, simulation size $P$, target $\rho_{\rm ESS}=1/2$.
\STATE Compute $d_m=D(s^{(m)},s^{\rm o})$, the empirical $\alpha$-quantile $\widehat\varepsilon_\alpha^{\rm pilot}$ of $d_{1:M_{\rm PPS}}$ and the pilot set $\widehat{\mathcal A}_\alpha=\{m:d_m\le\widehat\varepsilon_\alpha^{\rm pilot}\}$.
\FOR{$m\in\widehat{\mathcal A}_\alpha$}
  \STATE Simulate $s_{1:P}^{(m)}\overset{\rm iid}{\sim}p^S_{\theta^{(m)}}$.
\ENDFOR
\STATE Let $R_{\rm med}(\tau)=\operatorname{median}_{m\in\widehat{\mathcal A}_\alpha}R_P(s^{(m)}_{1:P};\tau)$, with $R_P$ as in~\eqref{eq:empirical-ess}.
\STATE Find $\widehat\tau=\min\{\tau>0:R_{\rm med}(\tau)\ge\rho_{\rm ESS}\}$ by bisection on $\log\tau$, which is valid because $R_{\rm med}$ is nondecreasing (Proposition~\ref{prop:monotone-rhat}).
\ENSURE $\widehat\tau$
\end{algorithmic}
\end{algorithm}
\begin{algorithm}
\spacingset{1}\small
\setlength{\algorithmicindent}{1.2em}
\caption{One step of Lamperti splitting (Lie--Trotter composition over coordinates)}\label{alg:lamperti}
\begin{algorithmic}[1]
\REQUIRE State $x=\widehat X_k$, step size $h$, CASR index set $\mathcal C$, increments $\Delta W\sim\mathcal N(0,hI_{n_r})$ shared by all coordinates.
\FOR{$i\in\mathcal C$, in a fixed order}
  \STATE Compute the frozen coefficients $\tilde\alpha_i,\tilde\beta_i,\tilde\gamma_i,\tilde\delta_i$ from $x_{-i}$ (Appendix~\ref{app:casr-derivation}) and $\varsigma_i=\sqrt{\tilde\gamma_i+\tilde\delta_ix_i}$.
  \STATE Compute $\Delta B_i=\sum_{j}\nu_{ij}\sqrt{a_j(x)}\,\Delta W_j/\varsigma_i$ and the constants $b_i,c_i$ of~\eqref{eq:ode-subproblem}.
  \STATE $u\leftarrow2\varsigma_i/|\tilde\delta_i|$ \hfill (Lamperti transform)
  \STATE $u\leftarrow\Phi_{i,h}^{\rm ODE}(u)$ \hfill (exact drift flow, \eqref{eq:ode-subproblem})
  \STATE $u\leftarrow u+\mathrm{sign}(\tilde\delta_i)\,\Delta B_i$ \hfill (exact noise flow, \eqref{eq:sde-subproblem})
  \STATE $x_i\leftarrow\tilde\delta_iu^2/4-\tilde\gamma_i/\tilde\delta_i$, followed by the boundary rule of Appendix~\ref{app:boundary} \hfill (inverse transform)
\ENDFOR
\ENSURE $\widehat X_{k+1}=x$
\end{algorithmic}
\smallskip
\footnotesize Later coordinates are updated at the state already modified by earlier ones; this is the source of the spurious drift in Theorem~\ref{thm:spurious-drift}. For the Strang composition the maps $\Phi_{i,h}$ are composed symmetrically as in Section~\ref{sec:within-component}, with each map using the step size of its own substep.
\end{algorithm}
\begin{algorithm}
\spacingset{1}\small
\setlength{\algorithmicindent}{1.2em}
\caption{One step of the NDN scheme}\label{alg:ndn}
\begin{algorithmic}[1]
\REQUIRE State $x=\widehat X_k$, step size $h$.
\STATE Draw $\Delta W^{(1)}\sim\mathcal N(0,(h/2)I_{n_r})$ and set $x\leftarrow\Pi_+\big(x+\nu\,\mathrm{diag}(\sqrt{a(x)})\,\Delta W^{(1)}\big)$ \hfill (noise half-step)
\FOR{$i=1,\ldots,d-1$}
  \STATE $x_i\leftarrow\Phi_{i,h/2}(x)$ \hfill (exact conditionally linear drift flow, \eqref{eq:cond-linear-drift})
\ENDFOR
\STATE $x_d\leftarrow\Phi_{d,h}(x)$
\FOR{$i=d-1,\ldots,1$}
  \STATE $x_i\leftarrow\Phi_{i,h/2}(x)$
\ENDFOR
\STATE Draw $\Delta W^{(2)}\sim\mathcal N(0,(h/2)I_{n_r})$ independently and set $x\leftarrow\Pi_+\big(x+\nu\,\mathrm{diag}(\sqrt{a(x)})\,\Delta W^{(2)}\big)$ \hfill (noise half-step)
\ENSURE $\widehat X_{k+1}=x$
\end{algorithmic}
\smallskip
\footnotesize The coefficients $\tilde\alpha_i,\tilde\beta_i$ of the drift flows are recomputed from the current state at every substep; $\Pi_+$ is the componentwise projection $\max(\cdot,0)$.
\end{algorithm}

\clearpage
\section{Auxiliary lemmas}
\label{app:lemmas}

\paragraph*{Notation.}
Consider the CLE~\eqref{eq:cle-vector}. For $x\in\R^d_+$, denote
\[
\mu(x)=\nu\,a(x),\quad
G(x)=\nu\,\mathrm{diag}\big(\sqrt{a(x)}\big)\in\R^{d\times n_r},\quad
\Sigma(x)=G(x)G(x)^\top=\nu\,\mathrm{diag}(a(x))\,\nu^\top,
\]
and let $v_i(x)^\top$ denote the $i$th row of $G(x)$, so that $[v_i(x)]_j=\nu_{ij}\sqrt{a_j(x)}$ and $\Sigma_{i\ell}(x)=v_i(x)\cdot v_\ell(x)$, where $a \cdot b$ denotes the scalar product between $a$ and $b$. If species $i$ satisfies Assumption~\ref{ass:cond-linear}, then
\begin{equation}\label{eq:ccoef-app}
\tilde\alpha_i=\sum_{j\in J_i^c}\nu_{ij}\tilde\kappa_j,\quad
\tilde\beta_i=\sum_{j\in J_i}\nu_{ij}\tilde\kappa_j,\quad
\tilde\gamma_i=\sum_{j\in J_i^c}\nu_{ij}^2\tilde\kappa_j,\quad
\tilde\delta_i=\sum_{j\in J_i}\nu_{ij}^2\tilde\kappa_j,
\end{equation}
where $\tilde\kappa_j=\kappa_j(x_{-i})$ and $J_i$, $J_i^c$ are as in Section~\ref{sec:CASR}. These coefficients depend on $x_{-i}$ only. Write $\varsigma_i^2(x)=\tilde\gamma_i+\tilde\delta_ix_i$; then $\mu_i(x)=\tilde\alpha_i+\tilde\beta_ix_i$ and
\begin{equation}\label{eq:varsigma-norm}
\varsigma_i^2(x)=\sum_{j=1}^{n_r}\nu_{ij}^2a_j(x)=\|v_i(x)\|^2=\Sigma_{ii}(x).
\end{equation}

\subsection{One-step Lamperti increment}
\begin{lemma}[One-step Lamperti increment]\label{lem:lamperti-increment}
Let $x\in\R^d_+$ and  species $i$ satisfy Assumption~\ref{ass:cond-linear} with $\tilde\delta_i>0$ and $\varsigma_i(x)^2=\tilde\gamma_i+\tilde\delta_ix_i>0$, the coefficients being evaluated at $x_{-i}$. Let $\Delta W\sim\mathcal N(0,hI_{n_r})$,  $\Delta B_i=v_i(x)\cdot\Delta W/\varsigma_i(x)$, and  $\Delta X_i=X'_i-x_i$, where $X_i'$ is the Lie--Trotter Lamperti update of coordinate $i$ over a step $h$ (ODE flow, then SDE flow driven by $\Delta B_i$, then inverse transform) with $X_{-i}$ frozen at $x_{-i}$. Then, as $h\downarrow0$,
\begin{equation}\label{eq:lamperti-increment}
\Delta X_i=h\,\mu_i(x)+v_i(x)\cdot\Delta W+R_i,
\end{equation}
where
\begin{equation}\label{eq:R-i}
R_i=\frac{\tilde\delta_i}{4}\big((\Delta B_i)^2-h\big)+\frac{\tilde\delta_i}{2}\,\zeta_i\,\Delta B_i+\rho_i,
\end{equation}
and $\zeta_i=O(h)$ and $\rho_i=O(h^2)$ are deterministic functions of $(x,h)$. In particular $R_i=O_p(h)$ and $\E(R_i\mid x)=O(h^2)$.
\end{lemma}

\begin{proof}
Write $\tilde\alpha,\tilde\beta,\tilde\gamma,\tilde\delta,\varsigma$ for the quantities of coordinate $i$, and let $c=c_i$, $b=b_i=\tilde\beta/2$ be the constants of~\eqref{eq:ode-subproblem}.

\emph{Step 1: Lamperti coordinates.}
The transformed state is $U=2\varsigma/\tilde\delta$ with inverse $x_i=\tilde\delta U^2/4-\tilde\gamma/\tilde\delta$, and $\tilde\delta U/2=\varsigma$.

\emph{Step 2: ODE flow.}
Since $e^{2bh}=1+2bh+2b^2h^2+O(h^3)$,
\[
\Big(U^2+\frac cb\Big)e^{2bh}-\frac cb=U^2e^{2bh}+\frac cb\big(e^{2bh}-1\big)=U^2+2(bU^2+c)h+O(h^2).
\]
Taking the square root, $\Phi^{\rm ODE}_{i,h}(U)=U\sqrt{1+2(bU^2+c)h/U^2+O(h^2)}$, which gives the displacement
\begin{equation}\label{eq:zeta}
\zeta_i=\Phi^{\rm ODE}_{i,h}(U)-U=\Big(\frac cU+bU\Big)h+O(h^2),
\end{equation}
a deterministic quantity. 

\emph{Step 3: noise.}
The SDE flow gives $U^{**}=U+\zeta_i+\Delta B_i$. Since $\Delta B_i=v_i(x)\cdot\Delta W/\|v_i(x)\|$ by~\eqref{eq:varsigma-norm}, $\Delta B_i\sim\mathcal N(0,h)$.

\emph{Step 4: back-transform.}
With $\eta=U^{**}-U=\zeta_i+\Delta B_i$,
\begin{equation}\label{eq:deltaXi-expand}
\Delta X_i=\frac{\tilde\delta}{4}\big((U+\eta)^2-U^2\big)=\frac{\tilde\delta U}{2}\eta+\frac{\tilde\delta}{4}\eta^2=\varsigma\,\zeta_i+\varsigma\,\Delta B_i+\frac{\tilde\delta}{4}\big((\Delta B_i)^2+2\zeta_i\Delta B_i+\zeta_i^2\big).
\end{equation}

\emph{Step 5: collecting terms.}
By definition of $\Delta B_i$, $\varsigma\,\Delta B_i=v_i(x)\cdot\Delta W$: the normalization of the aggregated increment cancels the back-transform factor $\varsigma$. For the drift part, use $\varsigma/U=\tilde\delta/2$ and $\varsigma U=2\varsigma^2/\tilde\delta=2(\tilde\gamma+\tilde\delta x_i)/\tilde\delta$ in~\eqref{eq:zeta}:
\[
\varsigma\,\zeta_i=\Big(\frac{c\tilde\delta}{2}+\frac{2b(\tilde\gamma+\tilde\delta x_i)}{\tilde\delta}\Big)h+O(h^2).
\]
With $c=2\tilde\alpha/\tilde\delta-2\tilde\beta\tilde\gamma/\tilde\delta^2-1/2$ and $b=\tilde\beta/2$, one has $c\tilde\delta/2=\tilde\alpha-\tilde\beta\tilde\gamma/\tilde\delta-\tilde\delta/4$ and $2b(\tilde\gamma+\tilde\delta x_i)/\tilde\delta=\tilde\beta\tilde\gamma/\tilde\delta+\tilde\beta x_i$, so
\begin{equation}\label{eq:sigma-zeta}
\varsigma\,\zeta_i=\Big(\tilde\alpha+\tilde\beta x_i-\frac{\tilde\delta}{4}\Big)h+O(h^2).
\end{equation}
Inserting these two identities into~\eqref{eq:deltaXi-expand} and adding and subtracting $\tilde\delta h/4$,
\[
\Delta X_i=h(\tilde\alpha+\tilde\beta x_i)+v_i(x)\cdot\Delta W+\frac{\tilde\delta}{4}\big((\Delta B_i)^2-h\big)+\frac{\tilde\delta}{2}\zeta_i\Delta B_i+\rho_i,
\]
where $\rho_i=\varsigma\zeta_i-(\tilde\alpha+\tilde\beta x_i-\tilde\delta/4)h+(\tilde\delta/4)\zeta_i^2=O(h^2)$ is deterministic. This is~\eqref{eq:lamperti-increment}--\eqref{eq:R-i}, with $\mu_i(x)=\tilde\alpha+\tilde\beta x_i$.

\emph{Step 6: moments of $R_i$.}
$(\Delta B_i)^2-h=O_p(h)$ with mean zero, $\zeta_i\Delta B_i=O_p(h^{3/2})$ with mean zero (as $\zeta_i$ is deterministic and $\E\Delta B_i=0$), and $\rho_i=O(h^2)$. Hence $R_i=O_p(h)$ and $\E(R_i\mid x)=\rho_i=O(h^2)$. In particular $\E(\Delta X_i\mid x)=h\mu_i(x)+O(h^2)$: for a single coordinate with frozen $X_{-i}$ the Lamperti scheme is consistent with the CASR drift.
\end{proof}

\section{Proofs}
\label{app:proofs}

This section contains the proofs of Propositions~\ref{prop:cle-conditional-structure}, \ref{prop:normalizer-abc} and~\ref{prop:monotone-rhat} and of Theorems~\ref{thm:spurious-drift} and \ref{thm:free-energy-abc}. The first three concern the exponential tilt (Section~\ref{sec:tilted-sbi}); the last one concerns the splitting methods (Section~\ref{sec:CASR}) and relies on Lemma~\ref{lem:lamperti-increment}.

\subsection{Proof of Proposition~\ref{prop:cle-conditional-structure}}
\label{appendix-casr-proof}
\begin{proof}
Written componentwise, the CLE~\eqref{eq:cle-vector}
\citep{gillespie2000chemical} reads, for $i=1,\ldots,d$,
\begin{equation}\label{eq:cle-component-app}
\rd X_{t,i}
=
\sum_{j=1}^{n_r}\nu_{ij}\,a_j(X_t)\rd t
+
\sum_{j=1}^{n_r}\nu_{ij}\sqrt{a_j(X_t)}\rd W_{t,j}.
\end{equation}
Recall the partition
$J_i=\{j:a_j(x)\text{ depends on }x_i\}$,
$J_i^c=\{1,\ldots,n_r\}\setminus J_i$.
Under Assumption~\ref{ass:cond-linear}, when $X_{t,-i}$ is fixed
at $x_{-i}$ we write $\tilde\kappa_j=\kappa_j(x_{-i})$
for the resulting constants, and~\eqref{eq:cle-component-app} becomes
\begin{equation}\label{eq:cond-sde-app}
\begin{aligned}
\rd X_{t,i}
={}&
\Big(
\sum_{j\in J_i^c}\nu_{ij}\tilde\kappa_j
+
\sum_{j\in J_i}\nu_{ij}\tilde\kappa_jX_{t,i}
\Big)\rd t +
\sum_{j\in J_i^c}\nu_{ij}\sqrt{\tilde\kappa_j}\rd W_{t,j}
+
\sum_{j\in J_i}\nu_{ij}\sqrt{\tilde\kappa_jX_{t,i}}\rd W_{t,j}.
\end{aligned}
\end{equation}
The drift is affine,
$(\tilde\alpha_i+\tilde\beta_iX_{t,i})\rd t$,
with $\tilde\alpha_i$ and $\tilde\beta_i$ given in
Proposition~\ref{prop:cle-conditional-structure}.
The noise terms combine Brownian motions with constant coefficients
(reactions in $J_i^c$) and with state-dependent coefficients
(reactions in $J_i$). By L\'evy's characterization of Brownian motion
\citep[Section~3.3]{shreve1991brownian}, they aggregate into a single
term $\sqrt{\tilde\gamma_i+\tilde\delta_iX_{t,i}}\rd B_{t,i}$,
with $\tilde\gamma_i,\tilde\delta_i$ given in
Proposition~\ref{prop:cle-conditional-structure}.
This yields the scalar CASR equation~\eqref{eq:cir-type},
showing (i).

For a step in the numerical method starting at $\widehat X_k$, with
$\varsigma_i(\widehat X_k)>0$, the aggregated increment is
\begin{equation}\label{eq:aggregated-increment-app}
\Delta B_{k,i}
=
\frac{
\sum_{j\in J_i^c}\nu_{ij}\sqrt{\tilde\kappa_j}\,\Delta W_{k,j}
+
\sum_{j\in J_i}\nu_{ij}
\sqrt{\tilde\kappa_j\widehat X_{k,i}}\,\Delta W_{k,j}
}{
\sqrt{\tilde\gamma_i+\tilde\delta_i\widehat X_{k,i}}
}
=
\frac{v_i(\widehat X_k)\cdot\Delta W_k}
{\varsigma_i(\widehat X_k)},
\end{equation}
where $\Delta W_{k,j}\sim\mathcal N(0,h)$ are independent increments, drawn once per step and shared by
all species. This is how the correlation between the noises
of different species is preserved.

For the drift subproblem $\rd x=\nu a(x)\rd t$, the same
decomposition gives the conditional affine
ODE~\eqref{eq:cond-linear-drift}, with coefficients
$\tilde\alpha_i,\tilde\beta_i$ identified above. This show (ii).
\end{proof}

\subsection{Proof of Proposition~\ref{prop:normalizer-abc}}
\label{appendix-rayleigh-proof}
\begin{proof}
Fix a discrepancy value $d\ge0$. Since $\frac{\rd}{\rd\varepsilon}\exp(-\varepsilon^2/(2\tau^2))=-(\varepsilon/\tau^2)\exp(-\varepsilon^2/(2\tau^2))$,
\[
\int_d^\infty\frac{\varepsilon}{\tau^2}\exp\left(-\frac{\varepsilon^2}{2\tau^2}\right)\rd\varepsilon=\exp\left(-\frac{d^2}{2\tau^2}\right).
\]
Introducing an indicator for the lower integration limit, this reads
\begin{equation}\label{eq:rayleigh-identity}
\exp\left(-\frac{d^2}{2\tau^2}\right)=\int_0^\infty\mathds 1(d\le\varepsilon)\,\frac{\varepsilon}{\tau^2}\exp\left(-\frac{\varepsilon^2}{2\tau^2}\right)\rd\varepsilon.
\end{equation}
An exponential weight of a discrepancy $d$ is therefore a weighted integral of acceptance indicators over all tolerances. Setting $d=D(s,s^{\rm o})$ in~\eqref{eq:rayleigh-identity} and integrating with respect to $p^S_\theta$,
\[
Z_{\theta,\tau}=\int\left(\int_0^\infty\mathds 1\big(D(s,s^{\rm o})\le\varepsilon\big)\frac{\varepsilon}{\tau^2}\exp\left(-\frac{\varepsilon^2}{2\tau^2}\right)\rd\varepsilon\right)p^S_\theta(s)\rd s.
\]
All integrands are nonnegative, so Tonelli's theorem allows exchanging the order of integration:
\[
Z_{\theta,\tau}=\int_0^\infty\left(\int\mathds 1\big(D(s,s^{\rm o})\le\varepsilon\big)\,p^S_\theta(s)\rd s\right)\frac{\varepsilon}{\tau^2}\exp\left(-\frac{\varepsilon^2}{2\tau^2}\right)\rd\varepsilon=\int_0^\infty L_\varepsilon(\theta)\,\frac{\varepsilon}{\tau^2}\exp\left(-\frac{\varepsilon^2}{2\tau^2}\right)\rd\varepsilon.
\]
Finally, $\varepsilon\mapsto(\varepsilon/\tau^2)\exp(-\varepsilon^2/(2\tau^2))$ is nonnegative on $[0,\infty)$ and integrates to one, by~\eqref{eq:rayleigh-identity} with $d=0$. It is the Rayleigh density with scale $\tau$.
\end{proof}

\subsection{Proof of Theorem~\ref{thm:free-energy-abc}}
\label{appendix-lb-ub-proof}
\begin{proof}
Fix $\theta$, $\tau>0$ and $\varepsilon\ge0$, and let $\mathcal S$ denote the summary space. Write $Z=Z_{\theta,\tau}$, $F=F_\theta(\tau)=-\log Z$, $G=G_\tau(S,s^{\rm o})$ with $S\sim p^S_\theta$, and $c_\varepsilon=\exp(-\varepsilon^2/(2\tau^2))$. Define the acceptance region $B_\varepsilon=\{s\in\mathcal S:D(s,s^{\rm o})\le\varepsilon\}$ and $C_{\varepsilon,\tau}=\{s\in\mathcal S:G_\tau(s,s^{\rm o})\ge c_\varepsilon\}$. Since $G_\tau(s,s^{\rm o})\ge c_\varepsilon$ if and only if $D(s,s^{\rm o})\le\varepsilon$, we have $B_\varepsilon=C_{\varepsilon,\tau}$ and $L_\varepsilon(\theta)=p^S_\theta(C_{\varepsilon,\tau})$.

Because $G_\tau(s,s^{\rm o})^2=\exp(-D(s,s^{\rm o})^2/\tau^2)=G_{\tau/\sqrt2}(s,s^{\rm o})$, we have $\E(G^2)=Z_{\theta,\tau/\sqrt2}$ and
\begin{equation}\label{eq:var-G}
\Var(G)=Z_{\theta,\tau/\sqrt2}-Z^2.
\end{equation}

\emph{Upper bound.} As $G\ge0$ and $G\ge c_\varepsilon$ on $C_{\varepsilon,\tau}$,
\[
Z=\int G_\tau(s,s^{\rm o})\,p^S_\theta(\rd s)\ge\int_{C_{\varepsilon,\tau}}G_\tau(s,s^{\rm o})\,p^S_\theta(\rd s)\ge c_\varepsilon\,L_\varepsilon(\theta).
\]
Hence $L_\varepsilon(\theta)\le Z/c_\varepsilon=\exp(\varepsilon^2/(2\tau^2)-F)$. Since $L_\varepsilon(\theta)$ is a probability, it is also bounded by $1$, which gives the stated minimum.

\emph{Lower bound.} Assume $\eta>0$, that is, $Z>c_\varepsilon$ (equivalently $\varepsilon^2>2\tau^2F$). Let $\Lambda=Z-c_\varepsilon>0$ and $\mathcal V=\Var(G)$. For $u\ge0$ and every $s\in C_{\varepsilon,\tau}^c$ we have $G_\tau(s,s^{\rm o})<c_\varepsilon$, hence $Z-G_\tau(s,s^{\rm o})+u>\Lambda+u>0$. Therefore, for all $s$,
\[
(\Lambda+u)^2\,\mathds 1(s\in C_{\varepsilon,\tau}^c)\le\big(Z-G_\tau(s,s^{\rm o})+u\big)^2.
\]
Taking expectations under $p^S_\theta$ and using $\E(G)=Z$,
\[
(\Lambda+u)^2\,p^S_\theta(C_{\varepsilon,\tau}^c)\le\E\big((Z-G+u)^2\big)=\mathcal V+u^2,
\qquad\text{so}\qquad
p^S_\theta(C_{\varepsilon,\tau}^c)\le\frac{\mathcal V+u^2}{(\Lambda+u)^2}.
\]
The choice $u=\mathcal V/\Lambda\ge0$ gives $p^S_\theta(C_{\varepsilon,\tau}^c)\le\mathcal V/(\Lambda^2+\mathcal V)$, and thus
\[
L_\varepsilon(\theta)=1-p^S_\theta(C_{\varepsilon,\tau}^c)\ge\frac{\Lambda^2}{\Lambda^2+\mathcal V}.
\]
It remains to express this in the notation of the theorem. Dividing numerator and denominator by $Z^2$ and using $\Lambda/Z=1-c_\varepsilon/Z=\eta$ and, by~\eqref{eq:var-G}, $\mathcal V/Z^2=Z_{\theta,\tau/\sqrt2}/Z^2-1=\exp(D_2(q_{\theta,\tau}\|p^S_\theta))-1$, we obtain
\[
L_\varepsilon(\theta)\ge\frac{\eta^2}{\eta^2+\exp(D_2(q_{\theta,\tau}\|p^S_\theta))-1}.\qedhere
\]
\end{proof}

\subsection{Proof of Proposition~\ref{prop:monotone-rhat}}
\label{appendix-monotonicity-proof}
\begin{proof}
Fix $s_{1:P}$ and write $d_j=D(s_j,s^{\rm o})^2\ge0$. With $\beta=1/(2\tau^2)$ the tilting weights are $G_j=e^{-\beta d_j}$. Let $W(\beta)=\sum_{j=1}^Pe^{-\beta d_j}$ and $\psi(\beta)=\log W(\beta)$. By~\eqref{eq:empirical-ess},
\[
R_P(s_{1:P};\tau)=\frac{(\sum_jG_j)^2}{P\sum_jG_j^2}=\frac{W(\beta)^2}{P\,W(2\beta)},
\qquad
\log R_P=2\psi(\beta)-\psi(2\beta)-\log P.
\]
The function $\psi$ is smooth with $\psi'(\beta)=-\sum_j\rho_j(\beta)d_j$ and $\psi''(\beta)=\Var_{\rho(\beta)}(d)\ge0$, where $\rho_j(\beta)=e^{-\beta d_j}/W(\beta)$. Hence $\psi'$ is nondecreasing and, for every $\beta>0$,
\[
\frac{\rd}{\rd\beta}\log R_P=2\psi'(\beta)-2\psi'(2\beta)\le0.
\]
Thus $R_P$ is nonincreasing in $\beta$, that is, nondecreasing in $\tau=(2\beta)^{-1/2}$. (It is constant if and only if all $d_j$ coincide, in which case $R_P=1$.)

Finally, the median of finitely many numbers is a nondecreasing function of each of them, whichever convention is used for an even number of arguments. Since each $R_P(s_{1:P}^{(m)};\tau)$ is nondecreasing in $\tau$, so is their median $R_{\rm med}(\tau)$.
\end{proof}

\subsection{Proof of Theorem~\ref{thm:spurious-drift}}
\label{appendix-spurious-proof}
\begin{proof}
We use the notation of Appendix~\ref{app:lemmas}. All statements are small-$h$ expansions at a fixed interior state $x$, where $a_j(x)>0$ and each $a_j$ is $C^1$ (so that $x\mapsto v_i(x)$ is $C^1$ with $[\partial_{x_\ell}v_i(x)]_j=\nu_{ij}\,\partial_{x_\ell}a_j(x)/(2\sqrt{a_j(x)})$), and where every CASR coordinate has $\tilde\delta_i>0$ and $\tilde\gamma_i+\tilde\delta_ix_i>0$. We use repeatedly that, for deterministic $\xi,\eta\in\R^{n_r}$ and $\Delta W\sim\mathcal N(0,hI_{n_r})$,
\[
\E(\xi\cdot\Delta W)=0,\qquad\E\big((\xi\cdot\Delta W)(\eta\cdot\Delta W)\big)=h\,\xi\cdot\eta,
\]
and that every odd-degree polynomial in $\Delta W$ has zero expectation. We first treat the ordering ${\mathcal O}=\mathrm{id}$, in which the coordinates are updated in the order $1,\ldots,d$; the general case follows by relabeling the coordinates and replacing each condition $\ell<i$ by $\ell\prec_{\mathcal O} i$.

\emph{Step 1: one-coordinate expansion.}
If coordinate $i$ is updated while all other coordinates are frozen at a state $y$, Lemma~\ref{lem:lamperti-increment} gives
\begin{equation}\label{eq:one-step-proof}
\Delta X_i=h\,\mu_i(y)+v_i(y)\cdot\Delta W+R_i(y,\Delta W),
\end{equation}
where $R_i=O_p(h)$ has the explicit form~\eqref{eq:R-i}: its $O_p(h)$ part is the centered quadratic form $(\tilde\delta_i/4)((\Delta B_i)^2-h)$ and the remaining terms are $O_p(h^{3/2})$. This structure is used below for odd-moment cancellations.

\emph{Step 2: the mechanism for $d=2$.}
Let the ordering be $(1,2)$. Coordinate $1$ is updated at the initial state $x$, so $\Delta X_1=h\mu_1(x)+v_1(x)\cdot\Delta W+R_1$, $\E(\Delta X_1\mid x)=h\mu_1(x)+O(h^2)$ and $\Delta X_1=O_p(\sqrt h)$. Coordinate $2$ is updated at the stage state $x^{(2)}=(x_1+\Delta X_1,x_2)$. By~\eqref{eq:one-step-proof},
\[
\Delta X_2=h\,\mu_2(x^{(2)})+v_2(x^{(2)})\cdot\Delta W+R_2.
\]
The key point is that $x^{(2)}$ depends on $\Delta W$ through $\Delta X_1$, so $v_2(x^{(2)})$ is a random function of the same Gaussian increment that multiplies it. Since $\Delta X_1=O_p(\sqrt h)$, Taylor expansion about $x$ gives
\[
v_2(x^{(2)})=v_2(x)+\partial_{x_1}v_2(x)\,\Delta X_1+O_p(h),\qquad
h\,\mu_2(x^{(2)})=h\,\mu_2(x)+h\,\partial_{x_1}\mu_2(x)\,\Delta X_1+O_p(h^2),
\]
so that
\[
\Delta X_2=h\,\mu_2(x)+v_2(x)\cdot\Delta W+\Delta X_1\big(\partial_{x_1}v_2(x)\cdot\Delta W\big)+\widetilde R_2,
\]
where $\widetilde R_2$ collects $R_2$, the second-order Taylor terms of $v_2(x^{(2)})$ and the drift correction $h[\mu_2(x^{(2)})-\mu_2(x)]$. Each has conditional mean $O(h^2)$:
\begin{itemize}
\item $\E(R_2\mid x)=O(h^2)$ by Step~1;
\item the second-order Taylor term is $(\Delta X_1)^2(c\cdot\Delta W)$ for a deterministic vector $c$, whose leading part $(v_1(x)\cdot\Delta W)^2(c\cdot\Delta W)$ is an odd cubic polynomial in $\Delta W$, so its mean vanishes at leading order and is $O(h^2)$;
\item the drift correction is $h\,\partial_{x_1}\mu_2(x)\,\Delta X_1+O(h^2)$, with mean $h\cdot O(h)=O(h^2)$.
\end{itemize}
Next insert $\Delta X_1=v_1(x)\cdot\Delta W+h\mu_1(x)+R_1$:
\[
\Delta X_1\big(\partial_{x_1}v_2(x)\cdot\Delta W\big)=(v_1(x)\cdot\Delta W)\big(\partial_{x_1}v_2(x)\cdot\Delta W\big)+\big(h\mu_1(x)+R_1\big)\big(\partial_{x_1}v_2(x)\cdot\Delta W\big).
\]
The first term produces the spurious drift. The second has mean $O(h^2)$: the part with $h\mu_1(x)$ has zero mean because $\E\Delta W=0$; the leading part of $R_1$ is the centered quadratic Lamperti term, which is even in $\Delta W$, so its product with the odd factor $\partial_{x_1}v_2(x)\cdot\Delta W$ has zero mean; and the rest of $R_1$ is $O_p(h^{3/2})$, contributing $O(h^2)$. Therefore
\[
\E(\Delta X_2\mid x)=h\,\mu_2(x)+h\,v_1(x)\cdot\partial_{x_1}v_2(x)+O(h^2).
\]
Now $v_1(x)\cdot\partial_{x_1}v_2(x)=\sum_j\nu_{1j}\sqrt{a_j}\,\nu_{2j}\,\partial_{x_1}a_j/(2\sqrt{a_j})=\frac12\sum_j\nu_{1j}\nu_{2j}\,\partial_{x_1}a_j(x)=\frac12\partial_{x_1}\Sigma_{21}(x)$, because $\Sigma_{21}=\sum_j\nu_{2j}\nu_{1j}a_j$. This proves~\eqref{eq:spurious-mean} for $d=2$.

\emph{Step 3: general dimension.}
Define the stage states $x^{(1)}=x$ and $x^{(i)}=x+\sum_{\ell<i}e_\ell\,\Delta X_\ell$ for $i\ge2$, where $e_\ell$ is the $\ell$th unit vector. Since $\Delta X_\ell=O_p(\sqrt h)$, $x^{(i)}-x=O_p(\sqrt h)$. Applying~\eqref{eq:one-step-proof} at $x^{(i)}$ and expanding about $x$,
\[
v_i(x^{(i)})=v_i(x)+\sum_{\ell<i}\partial_{x_\ell}v_i(x)\,\Delta X_\ell+O_p(h),\qquad
h\,\mu_i(x^{(i)})=h\,\mu_i(x)+O_p(h^{3/2}),
\]
the latter correction having $O(h^2)$ conditional mean as in Step~2. Hence
\[
\Delta X_i=h\,\mu_i(x)+v_i(x)\cdot\Delta W+\sum_{\ell<i}\Delta X_\ell\big(\partial_{x_\ell}v_i(x)\cdot\Delta W\big)+\widetilde R_i,\qquad\E(\widetilde R_i\mid x)=O(h^2).
\]
Substituting $\Delta X_\ell=v_\ell(x)\cdot\Delta W+h\mu_\ell(x)+R_\ell$ and using the same odd-moment argument as in Step~2 for the terms involving $h\mu_\ell(x)$ and $R_\ell$,
\begin{equation}\label{eq:DeltaX-structure}
\Delta X_i=h\,\mu_i(x)+L_i+Q_i+\widehat R_i,\qquad
L_i=v_i(x)\cdot\Delta W,\quad
Q_i=\sum_{\ell<i}(v_\ell(x)\cdot\Delta W)\big(\partial_{x_\ell}v_i(x)\cdot\Delta W\big),
\end{equation}
with $\E(\widehat R_i\mid x)=O(h^2)$. Taking conditional expectations,
\[
\E(\Delta X_i\mid x)=h\,\mu_i(x)+h\sum_{\ell<i}v_\ell(x)\cdot\partial_{x_\ell}v_i(x)+O(h^2),
\]
and, as in Step~2, $v_\ell(x)\cdot\partial_{x_\ell}v_i(x)=\frac12\partial_{x_\ell}\Sigma_{i\ell}(x)$. Therefore
\[
\E(\Delta X_i\mid x)=h\,\mu_i(x)+\frac h2\sum_{\ell<i}\partial_{x_\ell}\Sigma_{i\ell}(x)+O(h^2).
\]
The function $\mu_i$ is the frozen-coordinate drift of Lemma~\ref{lem:lamperti-increment} and does not depend on the ordering. Undoing the relabeling gives~\eqref{eq:spurious-mean} with $b_i^{\mathcal O}(x)=\frac12\sum_{\ell\prec_{\mathcal O} i}\partial_{x_\ell}\Sigma_{i\ell}(x)$.

\emph{Step 4: characterization of a vanishing spurious drift.}
If $\partial_{x_\ell}\Sigma_{i\ell}\equiv0$ for all $i\neq\ell$, every term in $b_i^{\mathcal O}$ vanishes, so $b^{\mathcal O}\equiv0$ for every ordering $\mathcal O$. Conversely, suppose $b^{\mathcal O}\equiv0$ for every $\mathcal O$ and fix $i\neq\ell$. Choose an ordering in which $\ell$ is updated before $i$ and every other coordinate after $i$. Then $b_i^{\mathcal O}$ contains the single term $\ell$, so $0=b_i^{\mathcal O}(x)=\frac12\partial_{x_\ell}\Sigma_{i\ell}(x)$. As $i\ne\ell$ was arbitrary, the condition holds.
\end{proof}

\section{Derivation of the CASR form for CLEs}
\label{app:casr-derivation}

This section complements Section~\ref{sec:CASR}: it derives the conditional SDE of a species, the Lamperti transform with its two exactly solvable subflows, and the boundary treatment used in the numerical schemes.

\subsection{Boundary conditions}
\label{app:boundary}
For $\tilde\gamma_i=0$ one has $X=\tilde\delta_iU^2/4\ge0$ automatically, and for $\tilde\delta_i>0$, $\tilde\gamma_i>0$ the image of the boundary $X=0$ is $U_{\min}=2\sqrt{\tilde\gamma_i}/\tilde\delta_i$; this is used below.

\emph{The case $\tilde\gamma_i>0$.}
When $\tilde\gamma_i>0$, the diffusion coefficient $\sqrt{\tilde\gamma_i+\tilde\delta_ix}$ is nondegenerate at the $0$ boundary. 
The unconstrained SDE  then crosses below zero with positive probability, and enforcing $X\ge0$ amounts to choosing a boundary-constrained model. In $X$-space this is handled by projection or reflection: for a proposed state $X^*$ produced by EuM or Milstein, projection sets $X_{k+1,i}=\max(X^*,0)$ and reflection sets $X_{k+1,i}=|X^*|$. Under the Lamperti map the admissible set becomes $U\ge U_{\min}$ with $U_{\min}=2\sqrt{\tilde\gamma_i}/\tilde\delta_i$, the image of the boundary 0, so the equivalent projection in $U$-space is $U_{k+1,i}=\max(U^*,U_{\min})$.

\emph{The case $\tilde\alpha_i=\tilde\gamma_i=0$.}
When $\tilde\alpha_i=\tilde\gamma_i=0$ (as in the Lotka--Volterra model), the CASR diffusion is $\rd X_t=\tilde\beta X_t\rd t+\sqrt{\tilde\delta X}\rd B_t$, and the boundary $0$ is absorbing: once $X$ hits $0$, it stays there, because both drift and diffusion vanish. In $X$-space, projection implements absorption automatically. In $U$-space it does not, because the transformed SDE has additive noise. With $\tilde\gamma_i=0$, we have $U=2\sqrt{X/\tilde\delta_i}$, so the admissible boundary is $U_{\min}=0$. However, the drift flow $\Phi^{\rm ODE}_{i,h}(u)=\sqrt{(u^2+c_i/b_i)e^{2b_ih}-c_i/b_i}$ has $c_i=-1/2<0$, so $\Phi^{\rm ODE}_{i,h}(0)$ is not real; in practice it is set to $0$ through $\sqrt{\max(\cdot,0)}$, placing the intermediate state  at $u=0$, i.e.\ $x=0$. If the additive-noise substep were then applied, the update $U\leftarrow0+\Delta B$ would give $U\neq0$ almost surely, and the inverse map $X=\tilde\delta_iU^2/4>0$ almost surely, so the component would be revived from extinction. A projection in $U$-space is therefore not the analogue of projection in $X$-space. The correct analogue is a stopping rule: once the boundary is reached (equivalently $U\le0$, hence $X=0$), the component is marked as dead and no further noise is applied. Without this rule, Lamperti-based methods approximate a different boundary-conditioned process than the EuM and Milstein methods.

\emph{Gating diffusions on $[0,1]$.}
For gating-type diffusions bounded on $[0,1]$, we consider
\begin{equation}
\rd X_t=\big(\alpha(1-X_t)-\beta X_t\big)\rd t+\frac1{\sqrt N}\sqrt{\alpha(1-X_t)+\beta X_t}\rd B_t,
\end{equation}
with $\alpha,\beta>0$. None of the two boundaries 
is absorbing: at $0$, the drift is $\alpha>0$ and the diffusion is $\sqrt{\alpha/N}>0$, while at $1$, the drift is $-\beta<0$ and the diffusion is $\sqrt{\beta/N}>0$. The unconstrained diffusion  therefore leaves $[0,1]$ unless a boundary condition is imposed. We reflect the diffusion back into $[0,1]$ once it exits, so that EuM, Milstein and the Lamperti-based schemes all target the same reflected diffusion.

\subsection{Examples of propensity functions}
\label{app:casr-prop}
We omit the time dependence in $X$ to simplify notation.
The condition is checked separately for each species and each
reaction that changes it.

\emph{Mass-action kinetics.}
Assumption~\ref{ass:cond-linear} holds when
$\nu^-_{ij}\in\{0,1\}$ for each reaction with $\nu_{ij}\neq0$.
This includes bimolecular propensities such as $a_j(X)=k_jX_iX_k$
with $k\neq i$, since fixing $X_k$ leaves proportional dependence
on $X_i$. Thus the condition concerns the order of dependence
on each affected species.

\emph{Hill and Michaelis--Menten kinetics.}
Nonlinear dependence on one or several frozen species is absorbed
into $\kappa_j(x_{-i})$. Examples include
$a_j(X)=VX_k^n/(K^n+X_k^n)$ and
$a_j(X)=VX_k/(K+X_k)$ with $k\neq i$.
These factors may also multiply $X_i$, provided the remaining
factor is independent of $X_i$.

\emph{Propensities outside the assumption.}
For reactions with $\nu_{ij}\neq0$, the condition fails when
$a_j$ depends nonlinearly on $X_i$. Examples include dimerization,
$a_j(X)=k_jX_i(X_i-1)/2$, mass-action reactions with
$\nu^-_{ij}\ge2$, Hill kinetics in $X_i$, and
Michaelis--Menten kinetics with $X_i$ as the substrate.
In these cases, the conditional drift and variance must be
examined directly to determine whether a CASR representation
or an affine drift subproblem is available.

\section{Models and their CASR forms}
\label{app:all-models}

This section specifies the models used in the paper and gives their CASR forms. For each model we state the reactions or the SDE, the conditional coefficients $(\tilde\alpha_i,\tilde\beta_i,\tilde\gamma_i,\tilde\delta_i)$ obtained by freezing all coordinates but the $i$th, 
the exact conditionally linear drift flows, and the adjustments to guarantee that the numerical schemes preserve the boundary types. A detailed derivation is given for the Lotka--Volterra model; the remaining CRNs follow the same pattern. The Hodgkin--Huxley model is a diffusion approximation that is not a CRN. 

\subsection{The Lotka--Volterra reaction network}
\label{app:lv-sde}
The Lotka--Volterra (LV) predator--prey system consists of two species, $X_1$ (prey) and $X_2$ (predator), and three reactions with rate constants $\theta_1,\theta_2,\theta_3>0$:
\begin{align}
\mathcal R_1&:X_1\xrightarrow{\theta_1}2X_1,\label{eq:R1}\\
\mathcal R_2&:X_1+X_2\xrightarrow{\theta_2}2X_2,\label{eq:R2}\\
\mathcal R_3&:X_2\xrightarrow{\theta_3}\varnothing.\label{eq:R3}
\end{align}
The stoichiometric vectors are $\nu_1=(1,0)^\top$, $\nu_2=(-1,1)^\top$, $\nu_3=(0,-1)^\top$, and the mass-action propensities are $a_1(X)=\theta_1X_1$, $a_2(X)=\theta_2X_1X_2$, $a_3(X)=\theta_3X_2$. The CLE is \citep{golightly2011bayesian}
\begin{align}
\rd X_1(t)&=\big(\theta_1X_1-\theta_2X_1X_2\big)\rd t+\sqrt{\theta_1X_1}\rd W_1(t)-\sqrt{\theta_2X_1X_2}\rd W_2(t),\label{eq:CLE-X1}\\
\rd X_2(t)&=\big(\theta_2X_1X_2-\theta_3X_2\big)\rd t+\sqrt{\theta_2X_1X_2}\rd W_2(t)-\sqrt{\theta_3X_2}\rd W_3(t).\label{eq:CLE-X2}
\end{align}
\emph{Species $X_1$.} The partition is $J_1=\{1,2\}$ (propensities depending on $X_1$) and $J_1^c=\{3\}$. With $X_2=x_2$ fixed, $\tilde\kappa_1=\theta_1$, $\tilde\kappa_2=\theta_2x_2$ and $\tilde\kappa_3=\theta_3x_2$. Hence, by~\eqref{eq:ccoef-app},
\begin{align*}
\tilde\alpha_1&=\nu_{1,3}\tilde\kappa_3=0,&
\tilde\beta_1&=\nu_{1,1}\tilde\kappa_1+\nu_{1,2}\tilde\kappa_2=\theta_1-\theta_2x_2,\\
\tilde\gamma_1&=\nu_{1,3}^2\tilde\kappa_3=0,&
\tilde\delta_1&=\nu_{1,1}^2\tilde\kappa_1+\nu_{1,2}^2\tilde\kappa_2=\theta_1+\theta_2x_2.
\end{align*}
The aggregated Brownian increment is
\begin{equation}\label{eq:dB1}
\Delta B_{1,k+1}=\frac{\sqrt{\theta_1X_{1,k}}\,\Delta W_{1,k+1}-\sqrt{\theta_2x_2X_{1,k}}\,\Delta W_{2,k+1}}{\sqrt{(\theta_1+\theta_2x_2)X_{1,k}}}=\frac{\sqrt{\theta_1}\,\Delta W_{1,k+1}-\sqrt{\theta_2x_2}\,\Delta W_{2,k+1}}{\sqrt{\theta_1+\theta_2x_2}},
\end{equation}
where the factor $X_{1,k}$ cancels because $\tilde\gamma_1=0$. The conditional CASR form is
\begin{equation}\label{eq:CASR-X1}
\rd X_1(t)=(\theta_1-\theta_2x_2)X_1(t)\rd t+\sqrt{(\theta_1+\theta_2x_2)X_1(t)}\rd B_1(t).
\end{equation}
\emph{Species $X_2$.} Here, $J_2=\{2,3\}$, $J_2^c=\{1\}$, and with $X_1=x_1$ fixed, $\tilde\kappa_1=\theta_1x_1$, $\tilde\kappa_2=\theta_2x_1$, $\tilde\kappa_3=\theta_3$. Then
\begin{align*}
\tilde\alpha_2&=\nu_{2,1}\tilde\kappa_1=0,&
\tilde\beta_2&=\nu_{2,2}\tilde\kappa_2+\nu_{2,3}\tilde\kappa_3=\theta_2x_1-\theta_3,\\
\tilde\gamma_2&=\nu_{2,1}^2\tilde\kappa_1=0,&
\tilde\delta_2&=\nu_{2,2}^2\tilde\kappa_2+\nu_{2,3}^2\tilde\kappa_3=\theta_2x_1+\theta_3,
\end{align*}
\begin{equation}\label{eq:dB2}
\Delta B_{2,k+1}=\frac{\sqrt{\theta_2x_1}\,\Delta W_{2,k+1}-\sqrt{\theta_3}\,\Delta W_{3,k+1}}{\sqrt{\theta_2x_1+\theta_3}},
\end{equation}
and the conditional CASR form is
\begin{equation}\label{eq:CASR-X2}
\rd X_2(t)=(\theta_2x_1-\theta_3)X_2(t)\rd t+\sqrt{(\theta_2x_1+\theta_3)X_2(t)}\rd B_2(t).
\end{equation}
For both coordinates,  $\tilde\alpha_i=\tilde\gamma_i=0$. The conditional SDEs are therefore a CIR-type processes without constant drift or additive noise, and the inverse Lamperti map $U_i\mapsto X_i=\tilde\delta_iU_i^2/4$ is automatically nonnegative; extinction is treated as in Appendix~\ref{app:boundary}. The full two-dimensional system is approximated by alternating the updates of $X_1$ and $X_2$: on $[\tau_k,\tau_{k+1}]$, we first update $X_1$ given $X_{2,k}$, and then $X_2$ given the just-computed $X_{1,k+1}$. This is the outer, coordinate-wise splitting; the inner splitting is the Lie--Trotter or Strang decomposition within the Lamperti-transformed SDE of each coordinate.

\subsection{Hodgkin--Huxley with diffusion-approximated channel noise}
\label{sec:appendix-SHH}
We consider a stochastic Hodgkin--Huxley model with channel noise arising from finite populations of ion-channel subunits \citep{fox1994emergent}. The state consists of the membrane voltage $V$ and the gating variables $(X_1,X_2,X_3)=(m,h,n)$, where $X_i$ is the fraction of open subunits in a population of size $N_{X_i}$. Noise enters only through the gating dynamics. The voltage satisfies the membrane-current balance
\begin{equation}\label{eq:shh-V}
C \rd V_t=\Big(I_{\mathrm{app}}-g_{\mathrm{Na}}X_{t,1}^3X_{t,2}(V_t-V_{t,\mathrm{Na}})-g_{\mathrm{K}}X_{t,3}^4(V_t-V_{t,\mathrm{K}})-g_{\mathrm L}(V_t-V_{t,\mathrm L})\Big)\rd t,
\end{equation}
where $I_{\mathrm{app}}$ is constant.

For each gate at time $t$, let $O_{i}$ and $C_{i}$ be the numbers of open and closed subunits, so that $O_i+C_i=N_{X_i}$ and $X_i=O_i/N_{X_i}$, where we omit the time argument to simplify the notation. The gating dynamics are described by the two-state reaction pair
\[
\mathcal R_{i,+}:\ C_i\xrightarrow{\alpha_{X_i}(V_t)}O_i,\qquad
\mathcal R_{i,-}:\ O_i\xrightarrow{\beta_{X_i}(V_t)}C_i,\qquad i=1,2,3,
\]
with propensities $\alpha_{X_i}(V_t)C_i$ and $\beta_{X_i}(V_t)O_i$. Dividing the open-count CLE by $N_{X_i}$, using $C_i=N_{X_i}(1-X_i)$, and aggregating the two independent reaction noises yields
\begin{equation}
\rd 
X_{t, i}=\big(\alpha_{X_{i}}(V_t)(1-X_{t, i})-\beta_{X_{i}}(V_t)X_{t, i}\big)\rd t+\frac1{\sqrt{N_{X_{i}}}}\sqrt{\alpha_{X_{t, i}}(V_t)(1-X_{t, i})+\beta_{X_{i}}(V_t)X_{t, i}}\rd W_{t, i},\label{eq:hh-Xi-cle}
\end{equation}
where $W_1,W_2,W_3$ are independent standard Brownian motions. The opening and closing rates are positive nonlinear functions of $V$.

Freezing the voltage at $V_t=v$ turns these rates into constants, and each gate is of the CASR form
\begin{equation}\label{eq:hh-Xi-casr}
\rd 
X_{t, i}=\big(\tilde\alpha_i+\tilde\beta_iX_{t, i}\big)\rd t+\sqrt{\tilde\gamma_i+\tilde\delta_iX_{t, i}}\rd W_{t, i},
\end{equation}
with
\[
\tilde\alpha_i=\alpha_{X_i}(v),\qquad
\tilde\beta_i=-\big(\alpha_{X_i}(v)+\beta_{X_i}(v)\big),\qquad
\tilde\gamma_i=\frac{\alpha_{X_i}(v)}{N_{X_i}},\qquad
\tilde\delta_i=\frac{\beta_{X_i}(v)-\alpha_{X_{t, i}}(v)}{N_{X_i}}.
\]
Unlike in the LV example, $\tilde\delta_i$ may be negative. Nevertheless the conditional diffusion variance satisfies
\[
\tilde\gamma_i+\tilde\delta_ix_i=\frac{\alpha_{X_i}(v)(1-x_i)+\beta_{X_i}(v)x_i}{N_{X_i}}>0,\qquad x_i\in[0,1].
\]

For the voltage coordinate, freezing the gates at $(x_1,x_2,x_3)$ gives $\rd V_t=(\tilde\alpha_V+\tilde\beta_VV_t\rd t$ with
\[
\tilde\alpha_V=\frac{I_{\mathrm{app}}+g_{\mathrm{Na}}x_1^3x_2V_{_t,\mathrm{Na}}+g_{\mathrm K}x_3^4V_{_t,\mathrm K}+g_{\mathrm L}V_{_t,\mathrm L}}{C},\qquad
\tilde\beta_V=-\frac{g_{\mathrm{Na}}x_1^3x_2+g_{\mathrm K}x_3^4+g_{\mathrm L}}{C}.
\]
Thus, the voltage is a deterministic affine coordinate with $\tilde\gamma_V=\tilde\delta_V=0$. For positive capacitance and leak conductance, $\tilde\beta_V<0$, and the exact conditional flow over a step $h$ is
\[
\Psi_{V,h}(v)=e^{\tilde\beta_Vh}v+\frac{\tilde\alpha_V}{\tilde\beta_V}\big(e^{\tilde\beta_Vh}-1\big).
\]

The full system is approximated by a Strang splitting: an exact voltage half-step with the current gates frozen, a full step for each gate with the updated voltage frozen, and an exact voltage half-step with the updated gates frozen. Within the gating block, the three conditional SDEs are independent and can be approximated separately; each gate is approximated using Strang splitting in Lamperti transformed coordinates. The diffusion coefficient in~\eqref{eq:hh-Xi-cle} is nonzero at both $=0$ and $1$ boundaries, so the CLE does not itself preserve the physical interval $[0,1]$. In the numerical scheme, proposed gate values are reflected into $[0,1]$ after mapping back from Lamperti coordinates (Appendix~\ref{app:boundary}).

\subsection{The NF-$\kappa$B signalling circuit}
\label{sec:appendix-nfkb}
The NF-$\kappa$B signalling circuit has state
\[
X=(N_c,I_c,\mathrm{NI}_c,N_n,I_n,\mathrm{NI}_n,I_m,K_n,K_a,A_m,A,\mathrm{NI}_p)^\top.
\]
The subscripts $c$ and $n$ distinguish cytosolic and nuclear species, respectively, $I_m$ and $A_m$ are the corresponding mRNAs, $A$ is A20, and $K_n$, $K_a$ denote neutral and active IKK, respectively. Define
\[
H(N_n)=\frac{N_n^{n_{\rm H}}}{N_n^{n_{\rm H}}+(k\omega/k_v)^{n_{\rm H}}},\qquad
g(A)=\frac{k_{b\mathrm{A20}}\,\omega}{k_{b\mathrm{A20}}\,\omega+A\,\mathrm{TNF}},
\]
where $n_{\rm H}$ is the Hill exponent, and the implicit inactive IKK pool $K_i=[T_{\mathrm{IKK}}\omega-K_n-K_a]_+$ with $[z]_+=\max(z,0)$. Here, $\omega>0$ is the system-size parameter and $\mathrm{TNF}$ denotes the effective stimulus entering the reaction rates.

The circuit contains $25$ reaction channels with propensities
$a_j(X_t)$ listed in Table~\ref{tab:nfkb-reactions}.
The kinetic rate constants below incorporate the common time
rescaling used in the simulations. The species $I_p$ produced by reaction~5 is not tracked, so this reaction changes only $I_c$ in the retained state, and the inactive IKK pool is computed from the current values of $K_n$ and $K_a$ as $K_i=[T_{\mathrm{IKK}}\omega-K_n-K_a]_+$,
rather than evolved as a separate state variable.

\begingroup
\spacingset{1}
\small
\renewcommand{\arraystretch}{1.05}
\begin{longtable}{@{}cll@{}}
\caption{Reaction channels of the NF-$\kappa$B circuit and their propensities $\bar a_j(X)$.}\label{tab:nfkb-reactions}\\
\toprule
$j$ & Reaction & $\bar a_j(X)$\\
\midrule
\endfirsthead
\toprule
$j$ & Reaction & $\bar a_j(X)$\\
\midrule
\endhead
\bottomrule
\endfoot
\multicolumn{3}{@{}l}{\textit{Complex formation, modification, and transport}}\\
1 & $N_c+I_c\to\mathrm{NI}_c$ & $k_{a1a}N_cI_c/\omega$\\
2 & $\mathrm{NI}_c\to N_c+I_c$ & $k_{d1a}\mathrm{NI}_c$\\
3 & $N_n+I_n\to\mathrm{NI}_n$ & $k_vk_{a1a}N_nI_n/\omega$\\
4 & $\mathrm{NI}_n\to N_n+I_n$ & $k_{d1a}\mathrm{NI}_n$\\
5 & $K_a+I_c\to K_a+I_p$ & $k_{c1a}K_aI_c/\omega$\\
6 & $K_a+\mathrm{NI}_c\to K_a+\mathrm{NI}_p$ & $k_{c2a}K_a\mathrm{NI}_c/\omega$\\
7 & $\mathrm{NI}_p\to N_c$ & $k_{t2a}\mathrm{NI}_p$\\
8 & $N_c\to N_n$ & $k_{i1}N_c$\\
9 & $N_n\to N_c$ & $k_vk_{e1}N_n$\\
10 & $\mathrm{NI}_n\to\mathrm{NI}_c$ & $k_vk_{e2a}\mathrm{NI}_n$\\
11 & $I_c\to I_n$ & $k_{i3a}I_c$\\
12 & $I_n\to I_c$ & $k_vk_{e3a}I_n$\\
\midrule
\multicolumn{3}{@{}l}{\textit{Transcription, translation, and degradation}}\\
13 & $\varnothing\to I_m$ & $c_{1a}\omega H(N_n)$\\
14 & $I_m\to I_m+I_c$ & $c_{2a}I_m$\\
15 & $I_m\to\varnothing$ & $c_{3a}I_m$\\
16 & $I_c\to\varnothing$ & $c_{4a}I_c$\\
17 & $I_n\to\varnothing$ & $c_{4a}I_n$\\
18 & $\mathrm{NI}_c\to N_c$ & $c_{5a}\mathrm{NI}_c$\\
19 & $\varnothing\to A_m$ & $c_1\omega H(N_n)$\\
20 & $A_m\to A_m+A$ & $c_2A_m$\\
21 & $A_m\to\varnothing$ & $c_3A_m$\\
22 & $A\to\varnothing$ & $c_4A$\\
\midrule
\multicolumn{3}{@{}l}{\textit{IKK switching}}\\
23 & $K_i\to K_n$ & $k_pK_ig(A)$\\
24 & $K_n\to K_a$ & $\mathrm{TNF}\,k_aK_n$\\
25 & $K_a\to K_i$ & $k_iK_a$\\
\end{longtable}
\endgroup

Let $\nu\in\mathbb Z^{12\times25}$ contain the stoichiometric vectors of the retained species and $a(X)=(a_1(X),\ldots,a_{25}(X))^\top$. The complete CLE is
\begin{equation}\label{eq:nfkb-cle}
\rd X_t=\nu\,a(X_t)\rd t+\nu\,\mathrm{diag}\big(\sqrt{a(X_t)}\big)\rd W_t,\qquad W_t\in\R^{25},
\end{equation}
with independent standard Brownian motions. 

\subsubsection{CASR structure}
For $i\in\{1,\ldots,12\}\setminus\{8\}$, where $X_8=K_n$,
freezing the remaining coordinates gives
\[
\rd X_i=(u_i-v_iX_i)\rd t
+\sqrt{u_i+v_iX_i}\,\rd B_i.
\]
Here, $u_i$ and $v_i$ depend only on the frozen coordinates,
including $K_n$ (Table~\ref{tab:nfkb-uv}).
The conditional equation for $K_n$ itself is given in the next
subsection. The CASR coefficients of these eleven coordinates are
\[
\tilde\alpha_i=u_i,\qquad
\tilde\beta_i=-v_i,\qquad
\tilde\gamma_i=u_i,\qquad
\tilde\delta_i=v_i.
\]

\begin{table}[t]
\centering
\small
\renewcommand{\arraystretch}{1.35}
\caption{Production and loss coefficients $u_i$, $v_i$ of the NF-$\kappa$B coordinates other than $K_n$.}\label{tab:nfkb-uv}
\begin{tabular}{@{}c|ll@{}}
$X_i$ & $u_i$ & $v_i$\\
\hline
$N_c$ & $(k_{d1a}+c_{5a})\mathrm{NI}_c+k_{t2a}\mathrm{NI}_p+k_vk_{e1}N_n$ & $k_{a1a}I_c/\omega+k_{i1}$\\
$I_c$ & $k_{d1a}\mathrm{NI}_c+k_vk_{e3a}I_n+c_{2a}I_m$ & $(k_{a1a}N_c+k_{c1a}K_a)/\omega+k_{i3a}+c_{4a}$\\
$\mathrm{NI}_c$ & $k_{a1a}I_cN_c/\omega+k_vk_{e2a}\mathrm{NI}_n$ & $k_{d1a}+k_{c2a}K_a/\omega+c_{5a}$\\
$N_n$ & $k_{d1a}\mathrm{NI}_n+k_{i1}N_c$ & $k_vk_{a1a}I_n/\omega+k_vk_{e1}$\\
$I_n$ & $k_{d1a}\mathrm{NI}_n+k_{i3a}I_c$ & $k_vk_{a1a}N_n/\omega+k_vk_{e3a}+c_{4a}$\\
$\mathrm{NI}_n$ & $k_vk_{a1a}I_nN_n/\omega$ & $k_{d1a}+k_vk_{e2a}$\\
$I_m$ & $c_{1a}\omega H(N_n)$ & $c_{3a}$\\
$K_a$ & $\mathrm{TNF}\,k_aK_n$ & $k_i$\\
$A_m$ & $c_1\omega H(N_n)$ & $c_3$\\
$A$ & $c_2A_m$ & $c_4$\\
$\mathrm{NI}_p$ & $k_{c2a}K_a\mathrm{NI}_c/\omega$ & $k_{t2a}$
\end{tabular}
\end{table}

\subsubsection{The IKK coordinate $K_n$}
The coordinate $K_n$ gains through $K_i\to K_n$ and loses
through $K_n\to K_a$. With $K_a$ and $A$ fixed, define
\[
L=T_{\mathrm{IKK}}\omega-K_a,\qquad
q=k_pg(A),\qquad r=\mathrm{TNF}\,k_a.
\]
Since $K_i=\max(L-K_n,0)$, the conditional equation is
\begin{equation}\label{eq:nfkb-kn}
\rd K_n
=\big(q[L-K_n]_+-rK_n\big)\rd t
+\sqrt{q[L-K_n]_++rK_n}\,\rd B_{K_n}.
\end{equation}
For $K_n<L$, the inactive pool is $L-K_n$; for $K_n\ge L$,
it is zero and the reaction $K_i\to K_n$ is switched off.
This makes the conditional drift and diffusion variance
piecewise affine in $K_n$.

\subsubsection{Shared noise and the choice of splitting}
The conditional scalar representations do not remove the reaction-induced correlations. With $\Sigma(X)=\nu\,\mathrm{diag}(a(X))\,\nu^\top$, the cytosolic binding and dissociation reactions give
\[
\Sigma_{N_c,I_c}(X)
=a_1(X)+a_2(X)
=\frac{k_{a1a}}{\omega}N_cI_c+k_{d1a}\mathrm{NI}_c,
\qquad
\partial_{I_c}\Sigma_{N_c,I_c}(X)
=\frac{k_{a1a}}{\omega}N_c\neq0.
\]
The condition of Theorem~\ref{thm:spurious-drift} for a vanishing spurious drift fails. We therefore retain the joint stochastic update and split only the deterministic drift, which avoids the coordinate-wise composition.

\subsection{The Repressilator}
\label{app:repr-sde}
The Repressilator consists of three mRNA variables $M_1,M_2,M_3$ and three protein variables $P_1,P_2,P_3$, with state $X=(M_1,P_1,M_2,P_2,M_3,P_3)^\top$. Let $H(p)=\alpha_0+\alpha/(1+(p/K)^n)$ and $\rho(1)=3$, $\rho(2)=1$, $\rho(3)=2$, so that $M_i$ is repressed by $P_{\rho(i)}$. The reactions are
\[
\varnothing\xrightarrow{H(P_{\rho(i)})}M_i,\qquad
M_i\xrightarrow{\beta}M_i+P_i,\qquad
P_i\xrightarrow{\beta}\varnothing,\qquad
M_i\xrightarrow{\gamma}\varnothing,\qquad i=1,2,3,
\]
and the CLE is
\begin{align*}
\rd M_i&=\big(H(P_{\rho(i)})-\gamma M_i\big)\rd t+\sqrt{H(P_{\rho(i)})}\rd W_{4i-3}-\sqrt{\gamma M_i}\rd W_{4i},\\
\rd P_i&=\beta(M_i-P_i)\rd t+\sqrt{\beta M_i}\rd W_{4i-2}-\sqrt{\beta P_i}\rd W_{4i-1},\qquad i=1,2,3,
\end{align*}
where $W_1,\ldots,W_{12}$ are independent standard Brownian motions. Although $H$ is nonlinear, its argument is a different coordinate from the mRNA affected by the transcription reaction. Consequently, fixing the other coordinates makes the drift and the diffusion variance affine in the coordinate being updated. For $M_i$, fixing $P_{\rho(i)}=p_{\rho(i)}$ gives $\tilde\alpha_{M_i}=\tilde\gamma_{M_i}=H(p_{\rho(i)})$ and $\tilde\beta_{M_i}=-\gamma$, $\tilde\delta_{M_i}=\gamma$. For $P_i$, fixing $M_i=m_i$ gives $\tilde\alpha_{P_i}=\tilde\gamma_{P_i}=\beta m_i$ and $\tilde\beta_{P_i}=-\beta$, $\tilde\delta_{P_i}=\beta$. The CASR equations are
\begin{align*}
\rd M_i(t)&=\big(H(p_{\rho(i)})-\gamma M_i(t)\big)\rd t+\sqrt{H(p_{\rho(i)})+\gamma M_i(t)}\rd B_{M_i}(t),\\
\rd P_i(t)&=\beta(m_i-P_i(t))\rd t+\sqrt{\beta m_i+\beta P_i(t)}\rd B_{P_i}(t),
\end{align*}
and the aggregated increments, evaluated at the start of each substep, are
\begin{align*}
\Delta B_{M_i,k+1}&=\frac{\sqrt{H(p_{\rho(i)})}\,\Delta W_{4i-3,k+1}-\sqrt{\gamma M_{i,k}}\,\Delta W_{4i,k+1}}{\sqrt{H(p_{\rho(i)})+\gamma M_{i,k}}},\\
\Delta B_{P_i,k+1}&=\frac{\sqrt{\beta m_i}\,\Delta W_{4i-2,k+1}-\sqrt{\beta P_{i,k}}\,\Delta W_{4i-1,k+1}}{\sqrt{\beta m_i+\beta P_{i,k}}}.
\end{align*}
Here, $M_{i,k}$ and $P_{i,k}$ denote the component values at the start of the corresponding substep.

The outer splitting groups the protein and mRNA coordinates. With the mRNAs fixed, the three protein equations can be updated independently; with the proteins fixed, the three mRNA equations can be updated independently. A symmetric composition advances the proteins for half a step, the mRNAs for a full step, and the proteins for another half step. Within each conditional SDE, the Lamperti-based splitting proceeds as for LV. Unlike LV, nonnegativity does not follow from the inverse Lamperti map alone, because the constant variance coefficient $\tilde\gamma_i$ is generally positive; in the implementation, nonnegativity is enforced by projection at zero after each component update (Appendix~\ref{app:boundary}).

\section{Additional simulation results}
\label{app:additional-results}

\subsection{Hodgkin--Huxley: summary-statistic error}
\label{app:hh-res}
\begin{figure}[!t]
    \centering
    \includegraphics[width=\linewidth]{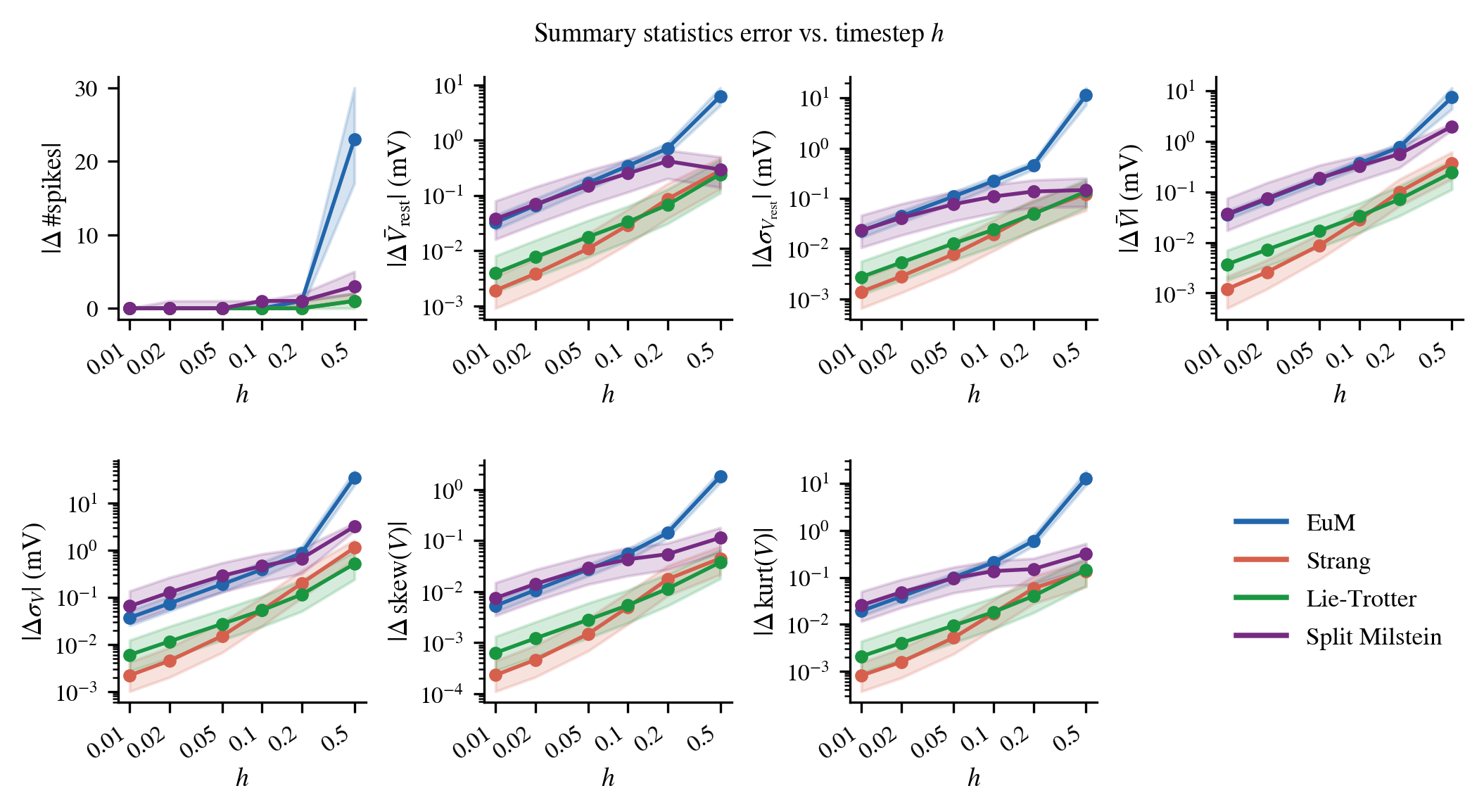}
    \caption{Hodgkin--Huxley summary-statistic error as a function of the timestep.
    Curves show the median paired absolute error over $10{,}000$ paths and
    shaded regions show the interquartile range. All methods use Brownian
    increments obtained by exact coarsening of the EuM reference increments at
    $h_{\mathrm{ref}}=10^{-4}$.}
    \label{fig:hh-summary-error}
\end{figure}

Figure~\ref{fig:hh-summary-error} reports the error of the summary statistics of the stochastic Hodgkin--Huxley model of Appendix~\ref{sec:appendix-SHH} as a function of the time step.

\subsection{NF-$\kappa$B: posterior contraction at paired simulation budgets}
\label{subsec:nfkb}
\begin{figure}[!t]
    \centering
    \includegraphics[width=\linewidth]{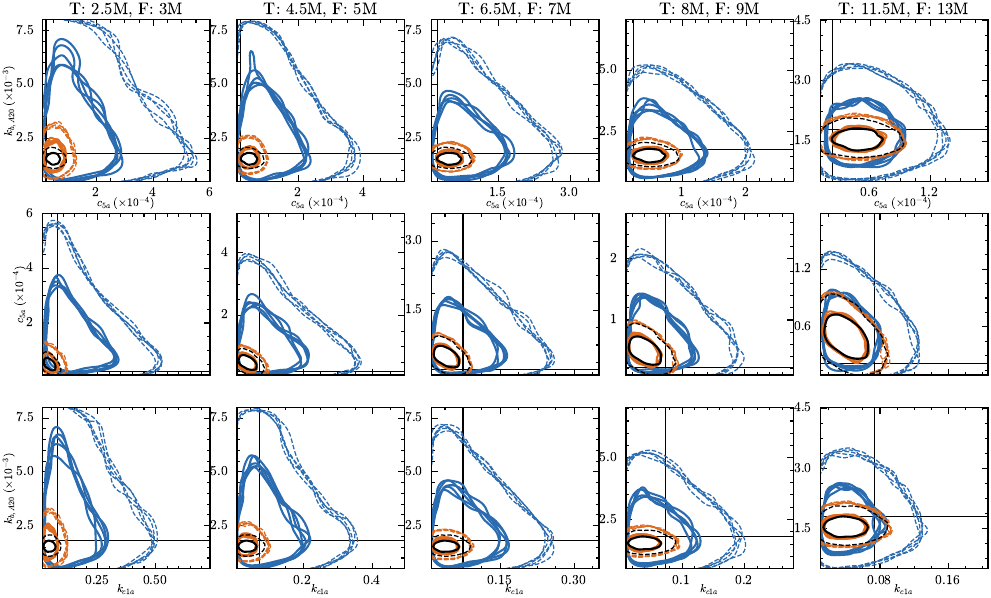}
    \caption{NF-$\kappa$B posterior contraction at paired simulator call budgets.
    Rows show marginal posterior regions for
    $(c_{5a},k_{b,\mathrm{A20}})$,
    $(k_{c1a},c_{5a})$, and
    $(k_{c1a},k_{b,\mathrm{A20}})$; columns correspond to the tilted (T)
    and forward (F) ABC--SMC budgets reported in the panel titles as medians across five runs.
    Each run uses the latest completed round not exceeding the simulation budget. Blue and orange
    contours denote five independent F and T ABC--SMC runs,
    respectively, while black contours show the fixed final forward
    reference posterior. Solid and dashed contours denote 50\% and 90\%
    HPD regions, and gray lines mark the true parameter values.}
    \label{fig:nfkb-tilted-contraction}
\end{figure}

Figure~\ref{fig:nfkb-tilted-contraction} compares the tilted (T) and forward (F) ABC--SMC samplers on the NF-$\kappa$B circuit of Appendix~\ref{sec:appendix-nfkb}.

\subsection{Repressilator: stability with respect to the time step}
\label{sec:repressilator-stability}
We consider the six-dimensional Repressilator CLE of Appendix~\ref{app:repr-sde} with initial condition $(M_1,P_1,M_2,P_2,M_3,P_3)=(0,40,0,20,0,60)$ and inferred parameter vector $(\alpha_0,\alpha,n,\beta)$, fixing $K=20$ and $\gamma=1$. The true parameter value is $(1,1000,2,5)$. Synthetic data are generated on $[0,100]$ with observation time step $\Delta=2$. The model is fully observed with no measurement noise. The prior specification is $\alpha_0\sim\mathcal U(0,10)$, $\alpha\sim\mathcal U(500,2500)$, $n\sim\mathcal U(0,10)$, and $\beta\sim\mathcal U(0,20)$. We compare EuM and Strang splitting at $A\in\{200,100,40,20\}$ steps per observation interval, corresponding to $h=\Delta/A\in\{0.01,0.02,0.05,0.1\}$.

\begin{figure}[!t]
    \centering
    \includegraphics[width=\linewidth]{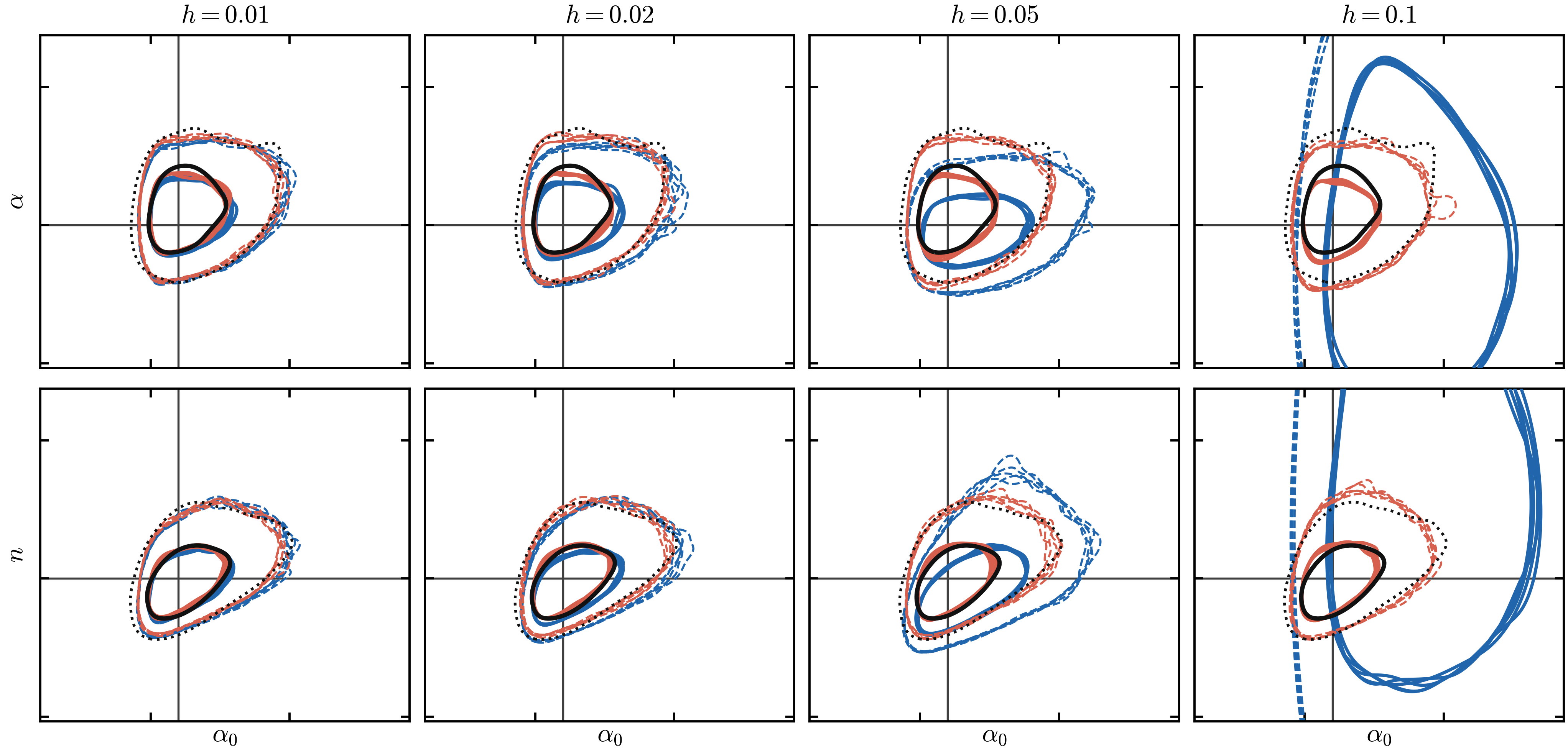}
    \caption{Repressilator numerical stability experiment. Contours show marginal
    posterior regions for $(\alpha_0,\alpha)$ and $(\alpha_0,n)$ at
    $h=\Delta/A\in\{0.01,0.02,0.05,0.1\}$ obtained via Lamperti
    splitting (red), EuM (blue), and the
    high-resolution EuM reference at $A=10{,}000$ (black). Solid and dashed contours
    denote 50\% and 90\% posterior regions, respectively.}
    \label{fig:repressilator_main}
\end{figure}

Figure~\ref{fig:repressilator_main} shows the two-dimensional marginal posteriors for $(\alpha_0,\alpha)$ and $(\alpha_0,n)$. At $h=0.01$, both methods are close to the reference, although the EuM posterior begins to depart from it at $h=0.02$. The discrepancy becomes substantial at $h=0.05$ and severe at $h=0.1$, whereas the Lamperti posterior remains concentrated near the reference throughout. 

\subsection{Preservation of oscillatory dynamics}
\label{app:oscillation-preservation}

We compare EuM and splitting on single realizations of the four models,
using the parameter values and initial conditions of the corresponding
inference experiments, without measurement noise. For each model, we
generate a fine-step EuM reference and obtain the Brownian increments
for all coarser simulations by summing increments from the same
Brownian path.

\begin{figure}[!t]
    \centering
    \includegraphics[width=\linewidth]{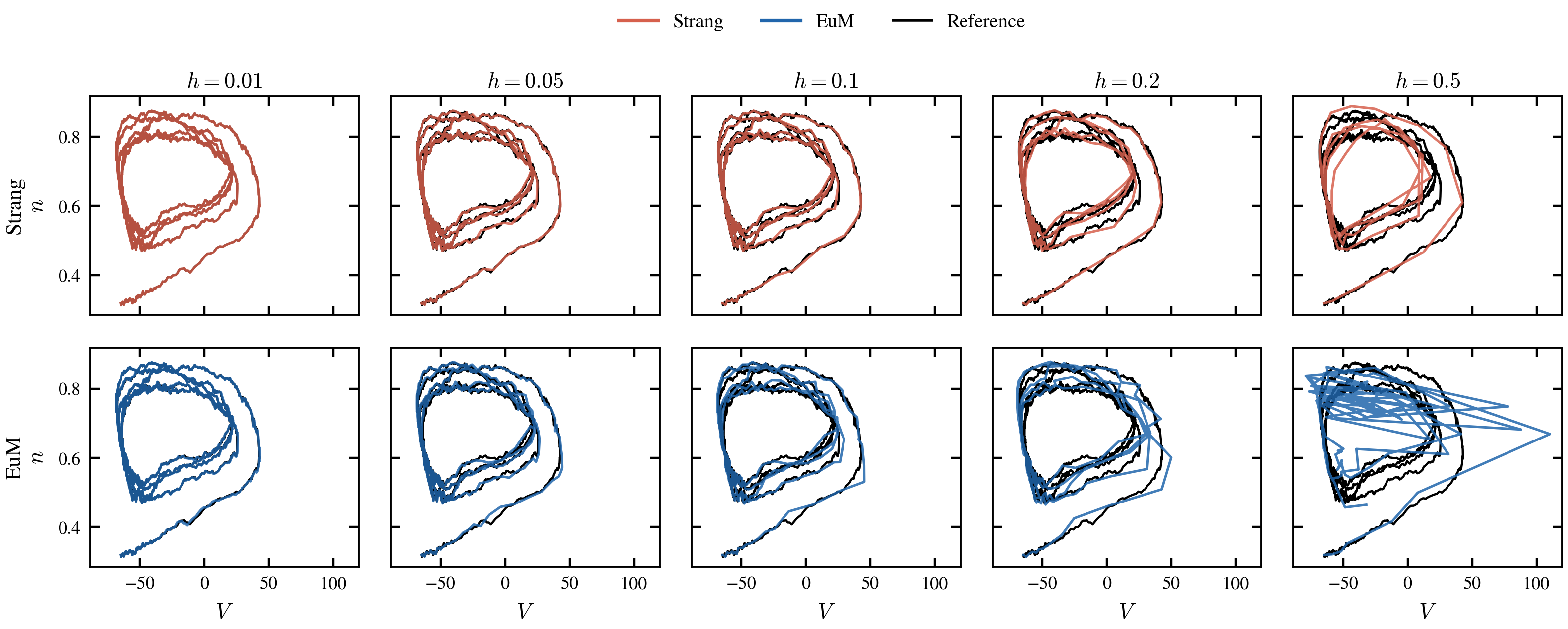}
    \caption{Hodgkin--Huxley phase portraits over $[0,50]$.
    Strang splitting (top, red) and EuM (bottom, blue) are compared
    with the EuM reference at $h_{\mathrm{ref}}=10^{-4}$ (black).}
    \label{fig:hh-oscillations}
\end{figure}

\emph{Hodgkin--Huxley.}
Figure~\ref{fig:hh-oscillations} shows the trajectories in the
$(V,n)$ plane over $[0,50]$, for time steps from $h=0.01$ to $0.5$.
Both methods closely follow the reference at small steps. At larger
steps, Strang splitting retains the characteristic spiking loops,
whereas EuM produces increasingly distorted voltage excursions,
particularly at $h=0.5$.

\begin{figure}[!t]
    \centering
    \includegraphics[width=\linewidth]{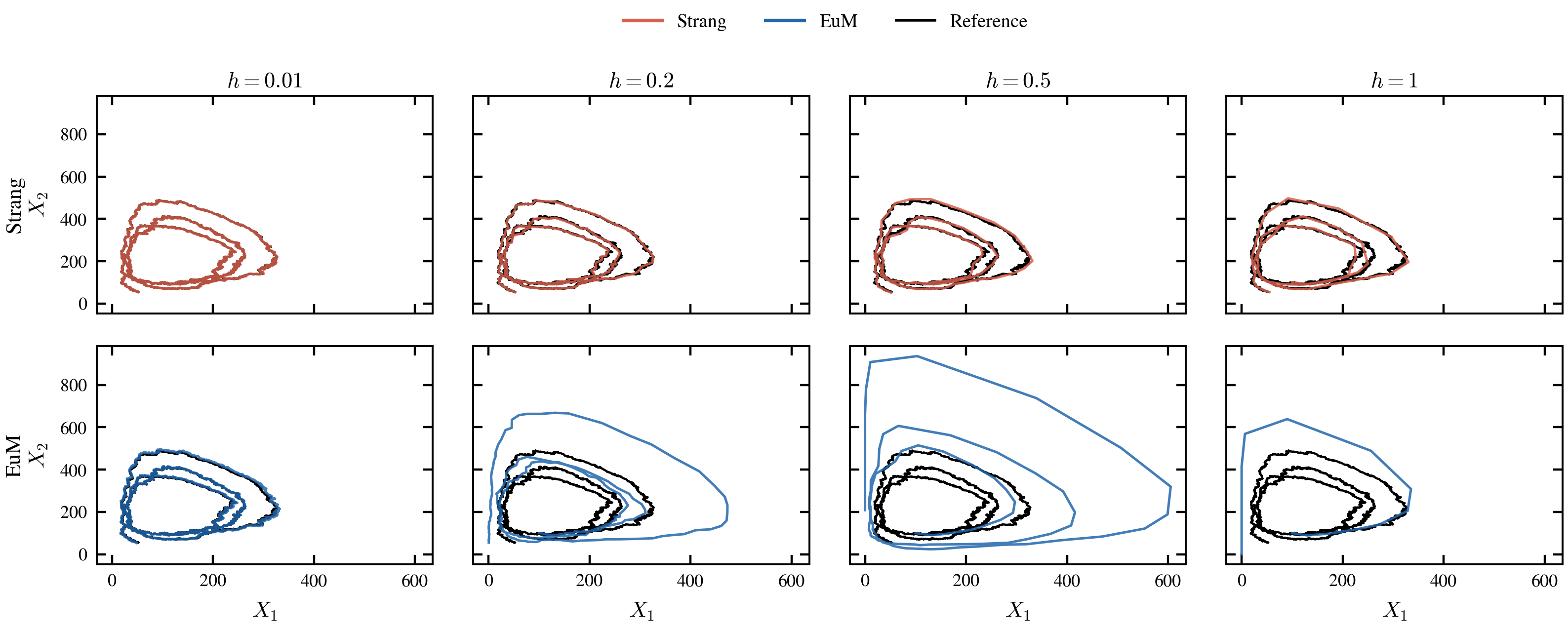}
    \caption{Lotka--Volterra phase portraits over $[0,50]$.
    Strang splitting (top, red) and EuM (bottom, blue) are compared
    with the EuM reference at $h_{\mathrm{ref}}=2\times10^{-4}$ (black).}
    \label{fig:lv-oscillations}
\end{figure}

\emph{Lotka--Volterra.}
Figure~\ref{fig:lv-oscillations} shows the prey--predator trajectories
over $[0,50]$, for $h\in\{0.01,0.2,0.5,1\}$. Strang splitting
remains close to the reference cycles throughout this range.
EuM increasingly distorts their amplitude and geometry as the time
step grows, and no longer reproduces the sequence of reference
cycles at $h=1$.

\begin{figure}[!t]
    \centering
    \includegraphics[width=\linewidth]{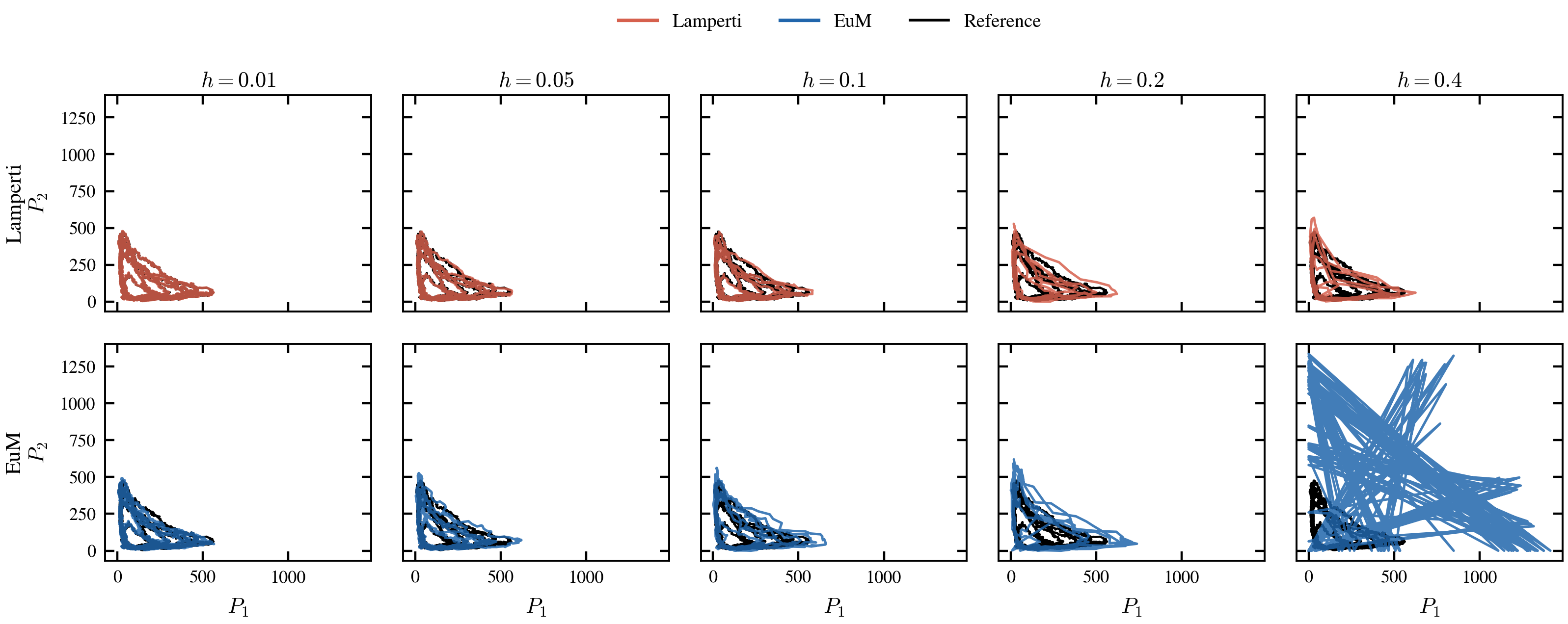}
    \caption{Repressilator phase portraits over $[0,50]$.
    Lamperti splitting (top, red) and EuM (bottom, blue) are compared
    with the EuM reference at $h_{\mathrm{ref}}=2\times10^{-4}$ (black).}
    \label{fig:repressilator-oscillations}
\end{figure}

\emph{Repressilator.}
Figure~\ref{fig:repressilator-oscillations} shows the protein
trajectories in the $(P_1,P_2)$ plane over $[0,50]$, for time steps
from $h=0.01$ to $0.4$. Lamperti splitting uses a symmetric
protein-half/mRNA-full/protein-half composition and retains the
oscillatory structure, although discrepancies increase at the
largest steps. EuM shows larger distortions and substantially
inflated amplitudes at $h=0.4$.

\begin{figure}[!t]
    \centering
    \includegraphics[width=\linewidth]{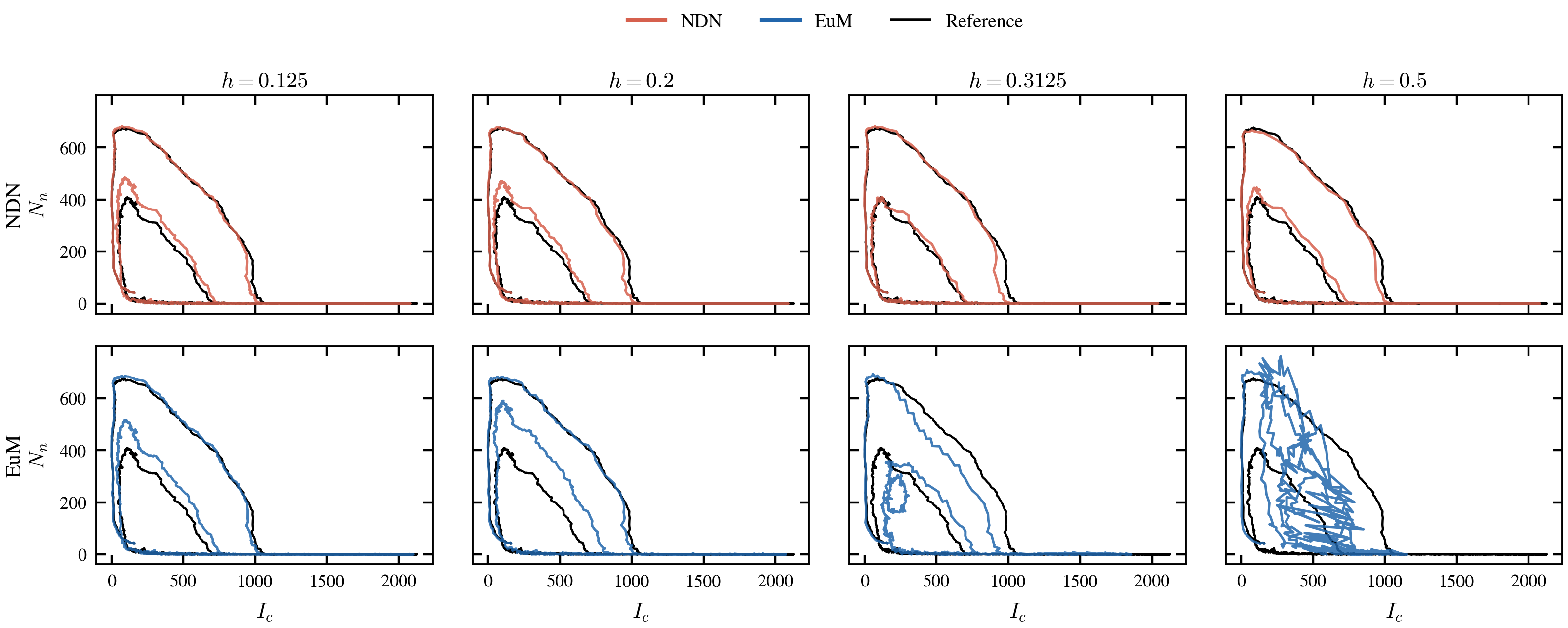}
    \caption{NF-$\kappa$B phase portraits over $[0,200]$.
    NDN splitting (top, red) and EuM (bottom, blue) are compared
    with the EuM reference at $h_{\mathrm{ref}}=1.25\times10^{-4}$ (black).}
    \label{fig:nfkb-oscillations}
\end{figure}

\emph{NF-$\kappa$B.}
Figure~\ref{fig:nfkb-oscillations} shows the trajectories in the
$(I_c,N_n)$ plane over $[0,200]$, for
$h\in\{0.125,0.2,0.3125,0.5\}$. NDN retains the main reference
excursions across the tested steps. In contrast, EuM increasingly
distorts their geometry and produces irregular excursions at
$h=0.3125$ and $0.5$.

\end{appendices}
\end{bibunit}
\end{document}